\PassOptionsToPackage{sort&compress}{natbib}
\documentclass[trackchanges,twocolumn, times]{aastex701}
\usepackage{amsmath}
\usepackage{hyperref}
\usepackage{multirow}
\usepackage{appendix}

\definecolor{andrea}{HTML}{8B008B}

\definecolor{anarya}{HTML}{129689}

\begin{document}

\title{Constraining the Transition from Neutron Star to Black Hole Formation}%Mapping the masses of compact remnants to stellar progenitors using gravitational wave observations}

\author[orcid=0000-0002-1681-7299,sname=Ceja, gname=Andrea]{Andrea Ceja}
\affiliation{Center for Interdisciplinary Exploration and Research in Astrophysics (CIERA), Northwestern  University, 1800 Sherman Ave, Evanston, IL 60201, USA}
\affiliation{Department of Physics and Astronomy, Northwestern University, 2145 Sheridan Rd., Evanston, IL  60208, USA}
\email[show]{andreaceja@u.northwestern.edu}

\author[orcid=0000-0002-7322-4748,sname=Ray, gname=Anarya]{Anarya Ray}
\affiliation{Center for Interdisciplinary Exploration and Research in Astrophysics (CIERA), Northwestern  University, 1800 Sherman Ave, Evanston, IL 60201, USA}
\affiliation{The NSF-Simons AI-Institute for the Sky (NSF-Simons SkAI), 875 N. Michigan Ave., Suite 4010,  Chicago, IL 60611}
\email[show]{\\ anarya.ray@northwestern.edu}

\author[orcid=0000-0001-9236-5469,sname=Kalogera, gname=Vassiliki]{Vassiliki Kalogera}
\affiliation{Center for Interdisciplinary Exploration and Research in Astrophysics (CIERA), Northwestern  University, 1800 Sherman Ave, Evanston, IL 60201, USA}
\affiliation{The NSF-Simons AI-Institute for the Sky (NSF-Simons SkAI), 875 N. Michigan Ave., Suite 4010,  Chicago, IL 60611}
\affiliation{Department of Physics and Astronomy, Northwestern University, 2145 Sheridan Rd., Evanston, IL  60208, USA}
\email[show]{\\vicky@northwestern.edu}

\begin{abstract}
Features of the remnant population inferred from gravitational-wave (GW) observations inform our understanding of the formation mechanisms of black holes (BHs) and neutron stars (NSs) in binary mergers. In particular, the shape of the mass spectrum in the transition region between the heaviest NS and the lightest BH is sensitive to the underlying supernova explosion mechanism and the uncertain transition of their stellar progenitors. Theoretical models predict the remnant mass distribution using different supernova explosion mechanisms; reconstructing features in the remnant--progenitor relationship can constrain these mechanisms. In this work, we present a new approach to analyzing the GW mass spectrum and show how we can empirically constrain the critical progenitor mass below which remnants are predominantly NSs. We demonstrate how the drop in the merger rate density from the NS peak to the BH plateau in the measured GW mass spectrum can be used to place a quantitative upper limit on the first transition mass between progenitors that predominantly produce NSs and those that produce BHs in abundance.%around the earliest transition between NS and BH formation by deriving an analytical mapping between the astrophysical remnant mass spectrum and the remnant--progenitor relationship. We then constrain this relationship empirically using GW observations from the LIGO-Virgo-KAGRA (LVK) detector network. We compare the inferred minimum progenitor mass for BH formation against theoretical predictions and explore the sensitivity of the inferred astrophysical constraints to population priors.

%We find that the proposed method can robustly distinguish between various explosion mechanisms from current and upcoming gravitational-wave observations. %, we infer theremnantpopulation with a flexible mass distribution model that does not impose a gap-like feature and compare our results with those of a notch-filter model. We find a gradual decline from the NS peak followed by a steady rise toward the 10 $M_\odot$ peak, in contrast to the sharper transition inferred with the notch-filter model. We then develop an analytical method to reconstruct the progenitor-remnant mass relation from the inferred mass spectrum, assuming a prescribed initial mass function and a monotonic relationship between remnant and progenitor masses.
\end{abstract}



\section{Introduction} \label{intro}
% \begin{enumerate}
%     \item{Supernova mechanisms, uncertainty, remnant mass function, compactness peaks.}
%     \item{GWs: constraining the mass-function with well understood selection effects}
%     \item{Uncertainties in binary evolution, and host environments. Robustness uptill the first compactness peaks}
%     \item{In this letter}
% \end{enumerate}
\noindent

Mapping the observed mass distribution of compact-object remnants back to their progenitor stars remains a significant challenge in stellar astrophysics, primarily because of substantial uncertainties in core-collapse and supernova explosion mechanisms~\citep[e.g.,][]{Sukhbold2016, Patton2022}. The key physical processes that determine the functional relationship between remnant and progenitor masses include the pre-collapse stellar structure, core collapse and bounce, the convective engine that drives the explosion, and post-explosion fallback \citep{Fryer_2012}. Neutrino-driven explosion calculations for single stars further reveal ``islands of explodability'' as a result of sensitivity to presupernova structure \citep{Sukhbold2016}---blurring the boundary between neutron star (NS) and black hole (BH) formation. Theoretical predictions for the remnant mass spectrum account for these distinct physical phenomena across a diverse range of progenitors \citep{Fryer_2012, Sukhbold2016, burrowsChannelsStellarmassBlack2025}. Some of these predictions can vary substantially depending on the adopted supernova prescriptions~\citep{Patton2022}; quantitative observational constraints can help resolve these uncertainties by enabling model comparison~\citep{Pejcha2012, Raithel2018}.
% \footnote{Throughout this Letter, progenitor mass refers to the zero-age main-sequence (ZAMS) mass rather than the stellar mass immediately preceding core collapse.}
% , such as the minimum progenitor mass for BH formation, $m_{\star, crit}$,

The key physical processes governing remnant formation vary across stellar mass ranges; we focus on the dominant physical dependencies and uncertainties in the low-mass region ($3$--$5\,M_\odot$) of the remnant mass spectrum. Depending on the physical assumptions, the NS-to-BH transition can occur over one or more progenitor mass ranges, with varying sensitivity to pre-collapse structure and metallicity-dependent evolution. For example, in the prescriptions considered by \citet{Fryer_2012}, the NS-to-BH transition occurs in the intermediate-mass progenitor range ($11\,M_\odot < m_\star < 30\,M_\odot$). In this range, the predicted remnant masses exhibit weak sensitivity to metallicity-dependent mass loss and are primarily determined by the amount of \textit{fallback}, which is highly sensitive to the explosion timescale. The delayed explosion prescription of \citet{Fryer_2012} permits weaker explosions and greater fallback, producing more BHs from lower-mass progenitors through this channel than the rapid explosion model. The latter yields no remnants in the $2$--$5\,M_\odot$ region, a feature motivated by the apparent mass gap in the observed population of low-mass X-ray binaries (LMXBs; see \citealp{Fryer2001}). The simulations of \citet{Sukhbold2016} also recover a gap in this region due to the scarcity of fallback supernovae in their explosion models, demonstrating that such a feature is not unique to the rapid prescription. Other explosion models have demonstrated that the explosion outcome also depends on the presupernova core structure \citep{patton2020}. Observational constraints on these population features can help distinguish among explosion prescriptions; recent detections~\citep{LIGOScientific:2020zkf, LVK2024GW230529, Wang2024G3425, Fishbach_2026} by LIGO-Virgo-KAGRA (LVK) and Gaia have already challenged models that predict a completely empty mass gap in the $2$--$5\,M_\odot$ range. Distinguishing among additional supernova models and their predictions~\citep{Schneider2023Bimodal, Rauf:2024gjz, GalaudageLamberts2025, Willcox2025Bimodal, Willcox:2025poh, Legred2026FailedSupernovae, Galaudage:2026opk} requires going beyond individual sources and analyzing the properties of observed remnants as an astrophysical population~\citep{Fishbach:2020ryj, farahBridgingGapCategorizing2022, Ye:2022qoe, Biscoveanu2023, KAGRA:2021duu, Ray:2025aqr, collaborationGWTC40PopulationProperties2025, mali2026guessworkgapimpactuncertainty, LIGOScientific:2026ctl}.

Gravitational waves~(GWs) provide a robust probe of the remnant mass distribution, with more than 400 GW detections by the LVK detector network \citep{Acernese_2014, LIGO-detector2015, kagra-detector} constraining the shape of the mass spectrum in the transition region between NSs and BHs. While selection effects and mass-measurement systematics in other observational probes, such as studies of X-ray binaries, can prove difficult to correct \citep{Casares_2013, siegel2023investigatinglowermassgap}, GW selection effects are well understood and accurately modeled \citep{Mandel2019, Vitale_2021, Gerosa_2024, Essick2025PhRvD.112j2001E, theligoscientificcollaboration2026gwtc50observationssecondfourth}. GW observations therefore offer a means of translating statistically inferred features of the remnant mass spectrum into \textit{quantitative} constraints on stellar remnant formation. Although Bayesian hierarchical inference provides quantitative constraints on population-level mass distributions, the implications of these distributions for the underlying remnant formation physics have largely been explored qualitatively. Quantifying this connection and assessing its sensitivity to population-model assumptions remain outstanding challenges. 

In this \textit{Letter}, we present a first mathematical framework for deriving empirical constraints from GW data on the critical progenitor mass, $m_{\star, \rm crit}$, below which remnants are predominantly NSs. We derive an analytical mapping that relates the drop in the inferred merger rate density between NS and BH remnants to this critical mass, above which BH formation becomes abundant. We adopt a flexible mass distribution model that can accommodate sharp features without explicitly imposing them. We investigate the robustness of the inferred critical progenitor mass by varying the slope of the progenitor mass function and the lower and upper bounds of the progenitor mass range used to normalize its cumulative distribution. We further examine the sensitivity of our results to the adopted remnant mass distribution model in the Appendix, where we compare our inference with that obtained using a model that explicitly parametrizes a gap between NS and BH populations. 

\section{Methods} \label{2}
% \begin{enumerate}
%     \item mass model: flexible parametrization
%     \item $f_{rem}$ calculation
% \end{enumerate}

In this section, we present our population analysis framework and the methodology for reconstructing the functional relationship between remnant and progenitor masses from GW observations.

\subsection{Population Analysis and Mass Model} \label{2.1}

We model the occurrence of compact binary mergers as an inhomogeneous Poisson process with a differential merger rate density in primary mass $m_1$, mass ratio $q$, component spin magnitudes $\chi_1 \text{ and }\chi_2$, and spin tilts $\theta_1 \text{ and }\theta_2$ at redshift $z$ given by

\begin{equation}
\begin{aligned}
    \frac{dR}{dm_1dqd\chi_1d\chi_2d\theta_1d\theta_2} 
    ={}&  p_m(m_1)  \times p_m(qm_1)  \\
    {}& \times m_1 \times f(q) \\
    {}& \times p(\chi_1,\chi_2,\theta_1,\theta_2) \\
    {}& \times R(z), 
\end{aligned}
\end{equation}

\noindent where $p_m$ is the remnant mass function and $q=m_2/m_1\leq1$ is the mass ratio, with $m_2$ denoting the mass of the secondary (lighter) binary component. The remnant mass functions for $m_1$ and $m_2$ are therefore $p_m(m_1)$ and $p_m(qm_1)$, respectively. We define $f(q)$ as the independent and identically distributed (IID) equal-pairing function of \citet{fishbachPickyPartnersPairing2020} and \citet{farahBridgingGapCategorizing2022, farahTwoKindComparing2024}.  
Finally, $p(\chi_1,\chi_2,\theta_1,\theta_2)$ is a probability distribution that models the population of component spin magnitudes and tilts, and $R(z)$ is the merger rate that evolves as a power law in $(1 + z)$ \citep{Fishbach2018,collaborationGWTC40PopulationProperties2025, theligoscientificcollaboration2026gwtc50observationssecondfourth}.

% \ac{Anarya to add motivation for mass distribution choices here.}

Our focus is the mass distribution, which we model using two broken power laws and two Gaussian peaks~(2BPL2P). Our model is parametrized by the following piecewise-defined function:

\begin{equation}
% p(m| \alpha_{\rm NS}, \alpha_0, m_{\min}, m_{\rm low}, m_{\min, BBH}) \propto
p(m| \vec{\lambda}) \propto
\begin{cases}
m^{-\alpha_{0}}, &m_{\min} < m \le m_{\rm low} \\[8pt]

m^{-\alpha_{1}}, & m_{\rm low} < m < m_{p, \rm BBH} \\[8pt]

\mathrm{BPL2P}(m|\vec{\lambda}_{\rm BPL2P}), & m \ge m_{p, \rm BBH}.
\end{cases}\label{eq:BPL}
\end{equation}
% \ac{todo: decide if i should split the NS/Bridge from the BH function. Agree on effective abbreviation for BBH component. }

Here, BPL2P has the same functional form as the default mass distribution model for binary black hole~(BBH) mergers adopted in previous studies, consisting of a broken power law and two Gaussian peaks~\citep{collaborationGWTC40PopulationProperties2025}. The vector $\vec{\lambda} = \{\alpha_{0}, \alpha_1, m_{\mathrm{min}}, m_{\rm low}, m_{\mathrm{min}, \rm BBH}, \vec{\lambda}_{\rm BPL2P}\}$ denotes the full set of mass distribution hyperparameters. 

This model is motivated by the previous work of \cite{Ray:2025aqr}, who investigated the low mass ($3$--$20\,M_{\odot}$) remnant population with a broken power law and a Gaussian peak~(at $m_{p,\rm{BBH}}$), the latter being necessary to capture the sharpness of the $10\,M_{\odot}$ BBH peak, with $\alpha_1$ denoting the slope of the power law toward smaller masses. We extend the model of \cite{Ray:2025aqr} at both ends by introducing two additional power laws, one for the binary neutron star~(BNS) region~(with slope $-\alpha_{0}$) and the other toward the high-mass BBH region. The break masses at either end are free parameters, with the lower break mass ($m_{\rm low}$) capable of capturing a local minimum in the mass spectrum between the BNS and BBH ranges, while an additional Gaussian peak is allowed to fit the excess of BBHs near the high-mass break. Our combined model therefore expands the BPL2P BBH model~(whose hyperparameters are denoted by $\vec{\lambda}_{\rm BPL2P}$) with an additional broken power law at the low-mass end that can flexibly capture the peaks and valleys of the remnant mass spectrum in the transition region between NSs and BHs. Our distribution function can fit for sharp drop offs in the merger rate, but does not explicitly model any gap or dearth-like feature in the $3-5M_{\odot}$ range.
%, where the minimum remnant mass is $m_{\mathrm{min}}$, the local minimum between the binary neutron star~(BNS) and the BBH regions is $m_{\rm low}$, and the location of the first BH peak is $m_{\mathrm{min}, \rm BBH}$. The interval $[m_{\mathrm{min}}, m_{\mathrm{min},\rm BBH}]$ therefore represents the low-mass region modeled as a broken power law (2BPL2P). The mass function for binary black holes (BBH) is parametrized by a broken power law with two Gaussian peaks (BPL2P) \citep{Ray:2025aqr}, with hyperparameters $\lambda_{\rm BBH} = \{\alpha_1, \alpha_2, \mu_{m,1}, \mu_{m,2}, \sigma_{m,1}, \sigma_{m,2}\}$, subject to the constraint $\mu_{m,1} = m_{\mathrm{min}, \rm BBH}$. 
The hyperparameters and their associated priors are summarized in Table~\ref{tab:hyperpriors}. %We note that although this mass model does not explicitly model sharp features in the NS-to-BH transition region, it can fit for a dearth if it were present in the underlying population.

We model the paring function $f(q)$, to be a piecewise continuous function, consisting of a power law and two truncated Gaussians~\citep{Fishbach:2020ryj, Biscoveanu2023}:

\begin{equation}
    f(q|\vec{\lambda}_f)\propto
    \begin{cases}
    q^{\beta},
    & m_{\min} < m_1 \le m_{\rm low}, \\[8pt]
    \mathcal{N_{\rm t}}(q|\mu_{1}, \sigma_{1}),
    & m_2 \le m_{\rm low} < m_1, \\[8pt]
    \mathcal{N_{\rm t}}(q|\mu_{2}, \sigma_{2}),
    & m_2 > m_{\rm low}.
    \end{cases}
\end{equation}

Here, $\vec{\lambda}_f = \{\beta, \mu_{1}, \sigma_{1}, \mu_{2}, \sigma_{2}\}$ denotes the set of pairing-function hyperparameters, and $\mathcal{N}_{\rm t}$ denotes a truncated Gaussian. This functional form is motivated by the fact that, at very low masses ($<3\,M_{\odot}$), the inferred mass-ratio distribution favors equal masses~\citep{Biscoveanu2023, LIGOScientific:2026ctl}. At intermediate masses, depending on the modeling assumptions, the inferred mass-ratio distributions exhibit a peak and a plateau away from $q=1$ for neutron star--black hole (NSBH) and BBH systems, respectively~\citep{Biscoveanu2023, Sridhar2025, Ray2026Subpop}. The first and second components have a lower mass-ratio bound of $m_{\rm min}/ m_1$ to enforce the minimum component mass, whereas the third component has a lower bound of $m_{\rm low}/ m_1$. Both Gaussian components have an upper mass-ratio bound of unity.% For the component spin magnitudes and orientations, we adopt an IID model following~\citet{collaborationGWTC40PopulationProperties2025, theligoscientificcollaboration2026gwtc50observationssecondfourth}. %Finally, we model the redshift evolution of the merger rate density as a power law in $(1 + z)$ \citep{Fishbach2018}. 

\subsection{Bayesian Hierarchical Inference} \label{bayesian inference}
We infer the hyperparameters of the mass distribution using a Bayesian hierarchical inference framework. We include 242 events from the fifth gravitational-wave transient catalog (GWTC-5.0), selected by requiring a false-alarm rate (FAR) of $<0.25\,\mathrm{yr}^{-1}$, consistent with the full-spectrum population analysis of~\citet{theligoscientificcollaboration2026gwtc50observationssecondfourth}. Compact binary mergers are treated as an inhomogeneous Poisson process. The population likelihood accounts for measurement uncertainties and observational selection effects, as described in previous studies~\citep[e.g.,][]{Loredo2002,Farr2015,Mandel2019,Vitale_2021,Essick2025PhRvD.112j2001E}. 
We infer the posterior distribution of the population hyperparameters from the LVK's publicly released parameter-estimation and sensitivity data~\citep{ligo_scientific_collaboration_and_virgo_2026_20348004} using nested sampling as implemented in the \texttt{gwpopulation} framework \citep{talbot2024gwpopulationhardwareagnosticpopulation}, which relies on \texttt{Bilby} \citep{bilby_paper}. To ensure the convergence of the Monte Carlo sums used in posterior evaluations~\citep{Farr_2019,Essick2022}, we apply a variance-based penalty to the likelihood, as proposed by \citet{10.1093/mnras/stad2968}. We set the maximum allowed log-likelihood variance to 1.%Selection effects are incorporated through the sensitive spacetime volume, computed using injection campaigns and the reweighting methods provided by \texttt{gwpopulation}. This procedure ensures that the inferred population properties are corrected for the varying detectability of compact binaries across parameter space. Convergence of the population inference is assessed through the nested-sampling diagnostics and by verifying the stability of the selection-function calculations.

\subsection{Remnant--Progenitor Mappings} \label{2.2}
We define the remnant--progenitor relationship as 

\begin{equation}
m_{\rm rem} = f_{rem}(m_\star),
\label{co-rem}
\end{equation}

where $m_{\rm rem}$ and $m_\star$ denote the remnant and progenitor masses, respectively.
We reconstruct $f_{rem}$ from the inferred remnant mass distribution given an assumed progenitor mass distribution. By the change-of-variables formula, the corresponding probability density functions (PDFs) satisfy 
\begin{equation}
    p_{\rm rem}(m_{\rm rem})dm_{\rm rem} = p_\star(m_{\star}) dm_{\star},
\end{equation}
where $p_{\rm rem}$ is the mass distribution of Eq.~\eqref{eq:BPL}, and $p_{\star}$ is the progenitor mass function. Integrating both sides over their corresponding mass intervals yields
\begin{equation}
\begin{aligned}
      P_{\rm rem}(m_{\rm rem}){}
      % & =\int_{m_{\star, min}}^{m_\star} p(x)dx\frac{1}{dm_{\rm rem}},\\
      {}& = P_{\star}(m_\star),
\end{aligned}
\end{equation}
where $P_{\rm rem}$ and $P_\star$ are the normalized cumulative distribution functions (CDFs) of the remnant and progenitor mass distributions, respectively. Inverting the remnant CDF, we obtain

\begin{equation}
    m_{\rm rem} = P^{-1}_{\rm rem} (P_{\star }(m_\star)). \label{remnant-progenitor}
\end{equation}

We adopt a fixed power-law progenitor mass function, $p_{\star}(m_{\star}) \propto m_{\star}^{-(1+\alpha)}$, where $\alpha$ is the slope parameter. We normalize its CDF over the interval $[m_{\star,\min},m_{\star,\max}]$ and similarly normalize the inferred remnant mass distribution over $[m_{\rm rem,\min},m_{\rm rem,\max}]$. For each posterior sample of the hyperparameters, we identify the critical progenitor mass as the value of $m_\star$ whose corresponding remnant mass is closest to a traditional BH formation threshold of $3\,M_\odot$:
\begin{equation}
    P^{-1}_{\rm rem} (P_{\star }( m_{\star,\rm{min}} ))= 3\,M_{\odot}.
\end{equation}

Note that for supernova treatments that yield monotonic remnant--progenitor relations up to progenitor masses of $\sim35M_{\odot}$~\citep{Fryer_2012}, $m_{\star,\rm{crit}}$ represents the first transition from NS to BH formation with increasing progenitor mass. For alternative prescriptions that allow both BH and NS formation down to very low progenitor masses~($<20\,M_{\odot}$; \citealp{patton2020,Sukhbold2016, Fryer_2022}), including stochastic functional forms of $f_{rem}$~\citep{Mandel_2020, Maltsev2025Explodability}, $m_{\star,\rm{crit}}$ represents the progenitor mass below which most progenitors produce NSs and above which BH formation first becomes comparable to or more common than NS formation. For a given progenitor mass function, the larger the underlying value of $m_{\star,\rm crit}$, the steeper the empirically inferred drop in the remnant mass distribution from the NS peak to $3\,M_{\odot}$.

While metallicity dependence can complicate this interpretation, our investigation focuses on the low-mass region of the remnant mass spectrum, where observations are dominated by mergers at low redshifts because of the limited cosmological reach of the LVK detectors~\citep{Abbott2020ObservingScenarios, LVK2024GW230529, Heinzel2025Correlations}. These low-redshift systems are expected to originate predominantly from high-metallicity progenitors ($Z=Z_{\odot}$ or $0.5\,Z_{\odot}$). However, depending on the merger delay time, compact binaries can form at high redshift in metal-poor environments and merge at lower redshift. Accounting for such effects requires modeling mass-dependent delay-time distributions, which is beyond the scope of our demonstration. We instead use our proposed mathematical framework to explore the astrophysical implications of the current low-mass sample. 
%We assume that $m_{\rm rem}$ is strictly monotonic in $m_{\star}$ up to the \textit{first} instance of BH formation. On this interval, the mapping between $m_{\star}$ and $m_{\rm rem}$ is therefore one-to-one, justifying our choice to derive $f_{rem}$ by using a change of variables.
%, because metallicity-dependent effects are negligible up to this threshold \citep{}. 

\section{Results} \label{3}
In this section, we present the three main findings. First, we show the posterior predictive distribution (PPD) of remnant masses inferred using the 2BPL2P model. Next, we present the corresponding remnant--progenitor relationship and the inferred critical progenitor mass. Finally, we examine the sensitivity of the remnant--progenitor relationship to variations in the slope and normalization bounds of the progenitor mass function. 

\begin{figure}[htp]
\centering
\begin{minipage}{0.48\textwidth}
    \centering
    \includegraphics[width=\linewidth]{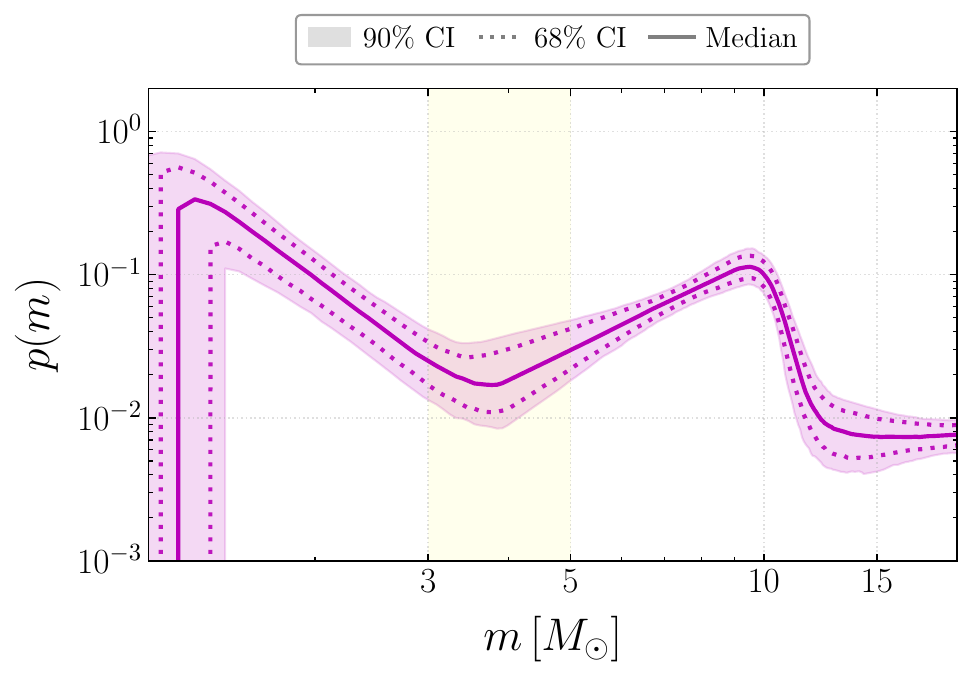}
    \caption{
    Posterior predictive distribution of remnant masses, combining the primary and secondary component masses, for the broken power law (2BPL2P; Eq.~\eqref{eq:BPL}) mass distribution model. Solid lines indicate the median, shaded bands represent the $90\%$ credible intervals (CIs), and dotted lines mark the $68\%$ CIs. The yellow shaded region highlights the $3$--$5\,M_\odot$ mass range. 
    }
    \label{fig:ppd}
\end{minipage}
\end{figure}

Figure~\ref{fig:ppd} shows the distribution of remnant masses inferred using the model described in Eq.~\eqref{eq:BPL}. The rate density peaks near $m = 1.2^{+0.2}_{-0.2}\,M_\odot$, decreases to $m_{\rm low} = 3.6^{+0.4}_{-0.7}\,M_\odot$, and rises smoothly to $10\,M_\odot$ with slope $\alpha_{0} = 2.2^{+1.1}_{-1.1}$. Here and throughout, uncertainties denote 90\% credible intervals (CIs), unless otherwise specified. Results above the $10\,M_\odot$ peak are consistent with the LVK's BH-only inference \citep[LVK]{Ray:2025aqr}. Following the falloff from the NS peak, we find a shallow rise to 10 $M_\odot$ (less than one order of magnitude), similar to the rise reported by \citet{Ray:2025aqr}. The transition between the two power laws produces a smooth dip separating the NS region from the low-mass BH peak. 

\begin{figure}[t]
\begin{minipage}{0.48\textwidth}
    \centering
    \includegraphics[width=0.97\textwidth]{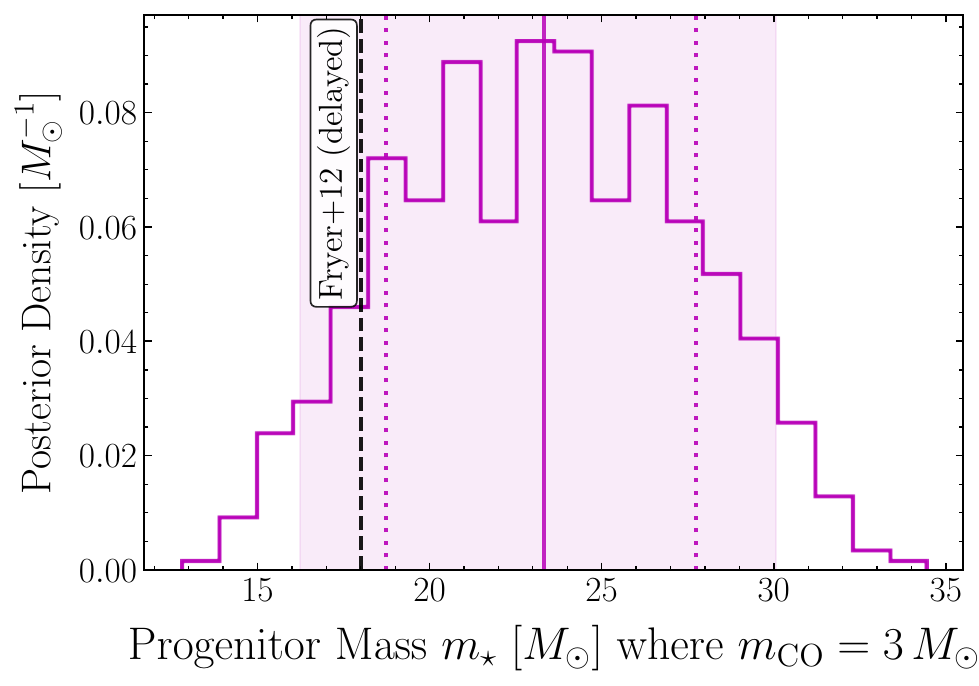}
    \caption{
    %Empirical constraints on the remnant--progenitor relationship (\textit{top}), obtained by transforming the inferred mass distribution in Figure~\ref{fig:ppd} using Eq.~\eqref{remnant-progenitor} for the 2BPL2P mass distribution model (Eq.~\eqref{eq:BPL}). The yellow shaded band marks the $90\%$ posterior CI of the NS-to_BH transition parameter, $m_{\rm low}$, inferred using the 2BPL2P model. \textit{Bottom:} 
    The posterior distribution of the critical progenitor mass, $m_{\star, \rm crit}$, below which remnants are predominantly NSs. The vertical dashed line marks the minimum progenitor mass for BH formation ($18\,M_\odot$) predicted by the delayed explosion prescription of \citet{Fryer_2012} at solar metallicity, which we use as a theoretical estimate of $m_{\star, \rm crit}$. We adopt fiducial progenitor integration bounds of $[8,45]\,M_\odot$ and a progenitor mass function slope of $\alpha=1.35$ for the remnant--progenitor mapping. The solid line indicates the median, the shaded region represents the $90\%$ CI, and dotted lines mark the $68\%$ CI. }
    \label{fig:progenitor_mapping}
\end{minipage}
\end{figure}

Figure~\ref{fig:progenitor_mapping} shows the empirical remnant--progenitor relationship obtained from the mass distribution inferred using the 2BPL2P model, following the method described in Section~\ref{2.2}. The inferred mapping depends on the adopted values of $\alpha$, $[m_{\star,\min},m_{\star,\max}]$, and $[m_{\rm rem,\min},m_{\rm rem,\max}]$. We set $[m_{\rm rem,\min},m_{\rm rem,\max}]=[1,5]\,M_\odot$ for our monotonic approximation to focus on progenitors that produce remnants within and below the NS-to-BH transition region. We adopt a fiducial Salpeter slope parameter of $\alpha=1.35$ and set the progenitor integration bounds to $[m_{\star,\min},m_{\star,\max}]=[8,45]\,M_\odot$ to encompass the intermediate progenitor mass range. We infer a critical progenitor mass of $m_{\star, \rm crit}=23.3^{+6.8}_{-7.1}\,M_\odot$, where the uncertainties represent the $90\%$ CI. We also show the critical progenitor mass of $18\,M_\odot$ predicted by the delayed prescription of \citet{Fryer_2012} at solar metallicity. This prediction lies within the inferred $90\%$ CI.
%and $27.4\,M_\odot$ and the N20 engine of \citet{Sukhbold2016}, respectively.
%Even at fixed metallicity, stellar-collapse models can predict successive NS-, BH-, NS-, and BH-forming intervals with increasing progenitor mass~\citep{Schneider2021Stripped, Maltsev2025Explodability}. 

\begin{figure}[t]
\begin{minipage}{0.48\textwidth}
    \centering
    \includegraphics[width=\linewidth]{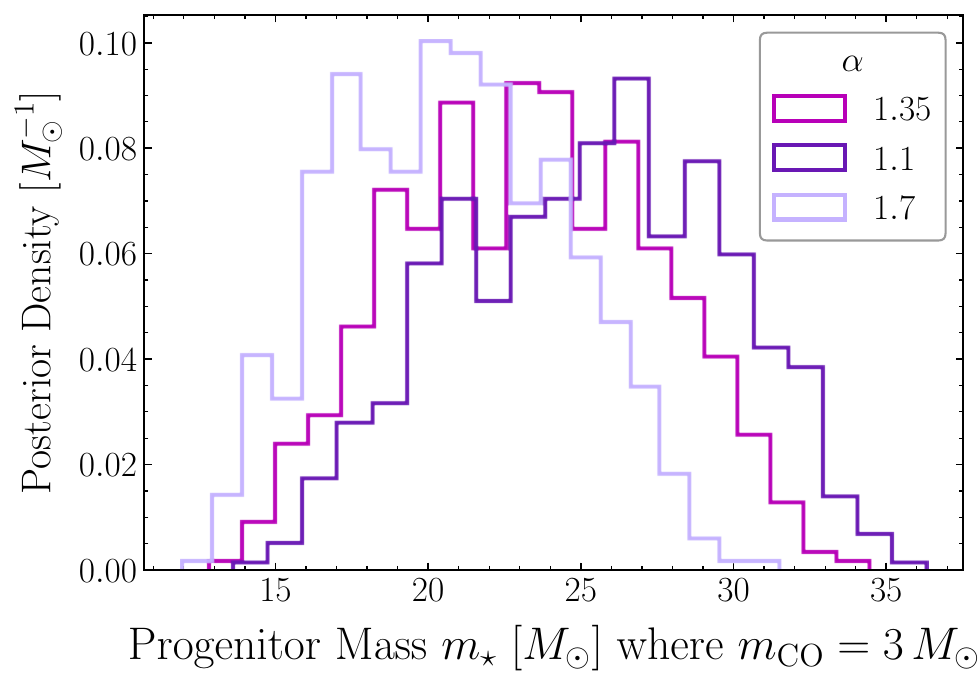}
    \caption{Posterior distributions of the critical progenitor mass, $m_{\star, \rm crit}$, inferred using the 2BPL2P population model for three slopes for the progenitor mass function from Eq.~\eqref{remnant-progenitor}: $\alpha=1.35$ (fiducial), $1.1$, and $1.7$. The progenitor integration bounds are fixed at $[m_{\star,\min},m_{\star,\max}]=[8,45]\,M_\odot$ for all three slopes. Vertical lines mark the corresponding posterior medians.}
    \label{fig:alpha_variations}
\end{minipage}
\end{figure}

\begin{figure}[t]
\begin{minipage}{0.48\textwidth}
    \centering
    \includegraphics[width=0.97\textwidth]{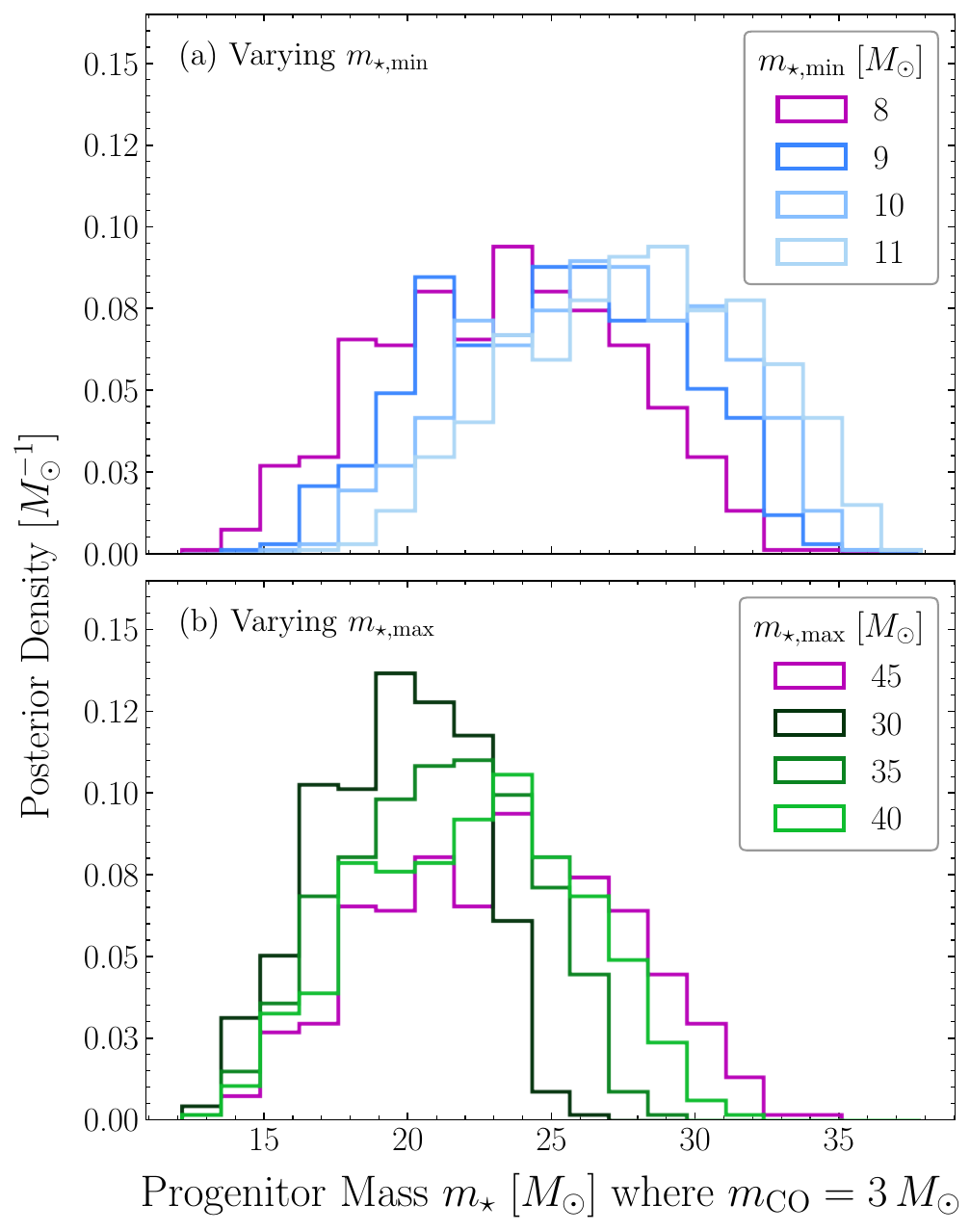}
    \caption{Posterior distributions of the critical progenitor mass, $m_{\star, \rm crit}$, inferred using the 2BPL2P population model for different integration bounds of the progenitor mass function with the slope fixed at $\alpha=1.35$. \textit{Top:} Variations of the lower integration bound, holding $m_{\star,\max}=45\,M_\odot$ fixed. \textit{Bottom:} Variations of the upper integration bound, holding $m_{\star,\min}=8\,M_\odot$ fixed. Vertical lines mark the corresponding posterior medians.}
    \label{fig:IMFmax}
\end{minipage}
\end{figure}

We vary the progenitor mass function slope, $\alpha$, and the progenitor integration bounds, $[m_{\star,\min},m_{\star,\max}]$, to test the sensitivity of the results to these assumptions (see Figures~\ref{fig:alpha_variations} and~\ref{fig:IMFmax}). We find that larger values of $\alpha$ yield steeper progenitor mass functions and place more weight on lower-mass progenitors, resulting in a smaller $m_{\star, \rm crit}$. Increasing $m_{\star,\max}$ shifts the inferred critical progenitor mass toward higher values, while decreasing $m_{\star,\min}$ shifts it toward lower values. The main features of the inferred remnant--progenitor relationship remain consistent across all choices. The variations and the corresponding constraints on $m_{\star, \rm crit}$ are summarized in Table~\ref{tab:progenitor_variations}. These tests demonstrate the robustness of our conclusions to variations in the assumed progenitor mass function over the ranges considered.

\begin{deluxetable}{lcccc}
\tablecaption{Sensitivity of the Critical Progenitor Mass to Progenitor Mass Function Assumptions
\label{tab:progenitor_variations}}
\tablehead{
    \colhead{Configuration} &
    \colhead{$\alpha$} &
    \colhead{$m_{\star,\min}$} &
    \colhead{$m_{\star,\max}$} &
    \colhead{$m_{\star,\rm crit}$} \\
    \colhead{} &
    \colhead{} &
    \colhead{($M_\odot$)} &
    \colhead{($M_\odot$)} &
    \colhead{($M_\odot$)}
}
\startdata
Fiducial & 1.35 & 8 & 45 & $23.3^{+6.8}_{-7.1}$ \\
\hline
\multirow{2}{*}{Slope}
& 1.10 & 8 & 45 & $25.4^{+6.8}_{-7.8}$ \\
& 1.70 & 8 & 45 & $20.7^{+6.3}_{-6.0}$ \\
\hline
\multirow{3}{*}{Lower bound}
& 1.35 & 9  & 45 & $25.1^{+6.6}_{-7.3}$ \\
& 1.35 & 10 & 45 & $26.8^{+6.3}_{-7.3}$\\
& 1.35 & 11 & 45 & $28.2^{+6.1}_{-7.3}$\\
\hline
\multirow{3}{*}{Upper bound}
& 1.35 & 8 & 30 & $19.7^{+3.8}_{-4.8}$ \\
& 1.35 & 8 & 35 & $21.1^{+4.9}_{-5.7}$ \\
& 1.35 & 8 & 40 & $22.3^{+5.8}_{-6.4}$ \\
\enddata
\tablecomments{The inferred critical progenitor masses are reported as posterior medians with 90\% CIs, assuming the onset of abundant BH formation occurs at $3\,M_\odot$. Each parameter is varied independently
relative to the fiducial configuration.}
\end{deluxetable}

\section{Astrophysical Implications} \label{4}

In this work, we present a mathematical framework that uses the empirical drop in the merger rate density of compact binaries from the NS peak to the BH bridge to constrain the critical progenitor mass below which remnants are predominantly NSs. For supernova engines that yield monotonic remnant--progenitor relations up to progenitor masses of $\sim35\,M_{\odot}$~\citep{Fryer_2012}, our critical mass represents the first transition from NS to BH formation with increasing progenitor mass. For alternative prescriptions that allow both BH and NS formation down to very low progenitor masses~($<20\,M_{\odot}$; \citealp{patton2020,Sukhbold2016, Fryer_2022}), including stochastic functional forms of $f_{rem}$~\citep{Mandel_2020, Maltsev2025Explodability}, $m_{\star,\rm{min}}$ represents the progenitor mass below which the bulk of progenitors produce NSs, as required by the empirically inferred drop in the remnant mass distribution from the NS peak to $3M_{\odot}$, given a progenitor mass function. % remnant mass function, derive an analytical mapping that relates progenitor mass to remnant mass and constrain the minimum progenitor mass for BH formation. With sufficient observational data, empirical constraints on the remnant--progenitor relationship and minimum progenitor mass for BH formation can, in principle, distinguish between competing theoretical models of stellar evolution and remnant formation, subject to assumptions about monotonicity and metallicity dependence.
We find a critical mass of $23.3^{+6.8}_{-7.1}\,M_\odot$, whose $90\%$ CI encompasses the critical progenitor mass of $18\,M_\odot$ predicted by the delayed prescription of \citet{Fryer_2012} at solar metallicity. We further find that assumptions about the remnant mass distribution affect the inferred mapping and the agreement between theoretical predictions and empirical constraints. The current data decisively favor a flexible model that does not explicitly impose a gap in the NS-to-BH transition region (see Appendix~\ref{app:pm_comparison}).  %\ac{todo: review latest burrows, add point about data not being restrictive enough yet} 

Our empirical approach to constraining the remnant--progenitor mass relationship motivates several extensions that we are currently investigating. %The monotonic relationship assumed to construct our mapping can be affected by physical mechanisms that govern the evolution of the remnant from birth to merger.
%that we are inferring $m_{\rm rem}$ at \textit{birth} instead of the \textit{final} $m_{\rm rem}$ at the time of binary coalescence. 
Future studies may need to account for additional interactions, such as mass transfer in isolated binaries or triple systems~\citep{van_Son_2022, Schneider2023Bimodal}, stellar collisions in dense star clusters, and accretion in gaseous environments~\citep{Mandel_2022}. These processes can alter the underlying mass distribution of the observed remnant population.

For binaries evolving in galactic fields, the most relevant uncertainties involve common-envelope evolution and stable mass transfer. %Both channels are considered as plausible dominant channels of observed BH masses in the low-mass end of the mass distribution \citep{van_Son_2022}.
Stellar winds, the stability of Roche lobe overflow, and the timescale of mass transfer (dynamical or thermal) further affect the mass accreted by a massive star's companion (see \citealp{Mapelli_2021} for an in-depth discussion). In dense and gaseous environments, the predicted effect of accretion on the merger rate density is sensitive to uncertainties in accretion models~\citep{Ye_2026}. 
Assessing how uncertainties in these evolutionary processes affect the inferred remnant--progenitor relationship therefore requires detailed comparisons with theoretical models. Such comparisons are currently underway. 

To empirically constrain the remnant--progenitor relationship while accounting for supernova engines that yield nonmonotonic or stochastic remnant--progenitor relationships, we aim to parametrize the mapping from progenitor mass to remnant mass using both strongly parametrized and flexible functional forms. This approach would allow us to simultaneously constrain the slope of the progenitor mass function and the remnant--progenitor relationship through population inference. This would provide a more self-consistent mapping and reduce potential systematic biases associated with the assumed progenitor mass function slope. A similar extension is warranted for metallicity. %Our progenitor CDF is normalized over a mass range extending to $45 M_\odot$, where metallicity-dependent stellar evolution starts to become increasingly important.
As future observations probe a broader range of redshifts with enhanced detector sensitivity, incorporating metallicity-dependent parametrizations will improve the robustness of the inferred mapping at the upper end of this mass range. With future GW catalogs, these extensions should enable precise and robust constraints on the progenitor masses associated with remnant formation, thereby reducing uncertainties in theoretical models of supernova explosion mechanisms.

\section{Acknowledgments} 
We thank Michael Zevin for useful suggestions and discussions. A.C. is supported by the National Science Foundation (NSF) award AST-2219109 and PHY-2512923. A.R. is supported by the NSF award  PHY-2512923 and the Center for Interdisciplinary Exploration and Research in Astrophysics (CIERA). V.K. is supported by the Gordon and Betty Moore Foundation (grant awards GBMF8477 and GBMF12341), through a Guggenheim Fellowship, and the D. I. Linzer Distinguished University Professorship fund. We are grateful for the computational resources provided by the LIGO laboratory and supported by National Science Foundation Grants PHY-0757058 and PHY-0823459. V.K. and A.R. gratefully acknowledge the support of the NSF-Simons AI-Institute for the Sky (SkAI) via grants NSF AST-2421845 and Simons Foundation MPS-AI-00010513. This material is based upon work supported by NSF’s LIGO Laboratory, which is a major facility fully funded by the National Science Foundation. This research has made use of data obtained from the Gravitational Wave Open Science Center (gwosc.org), a service of LIGO Laboratory, the LIGO Scientific Collaboration, the Virgo Collaboration, and KAGRA.

We acknowledge the use of Large Language Models (LLMs) in this work, specifically OpenAI’s ChatGPT (Astra 6.1) for generating plotting code, reviewing literature, and generating Overleaf tables. GitHub Copilot was used within Visual Studio Code to assist with code polishing and readability. LLMs were not used for any other aspect of this manuscript. The authors claim sole responsibility for idea conception, the manuscript text, and all associated code, results, and claims. Every line of LLM-generated code and text, every citation, and every Overleaf command has been checked for correctness and potential plagiarism by the authors to the best of their knowledge.
\appendix  \label{Appendix}
\section{Additional Results}
We present additional constraints on the remnant population, including the inferred mass-ratio distribution and a comparison of the PPDs obtained using the 2BPL2P and BPLD models. We further compare the corresponding remnant--progenitor relationship and report the posterior constraints on the 2BPL2P model hyperparameters.
\subsection{Mass-ratio Distribution}
\begin{figure}[htp]
\centering
\begin{minipage}{0.60\textwidth}
    \centering
    \includegraphics[width=\linewidth]{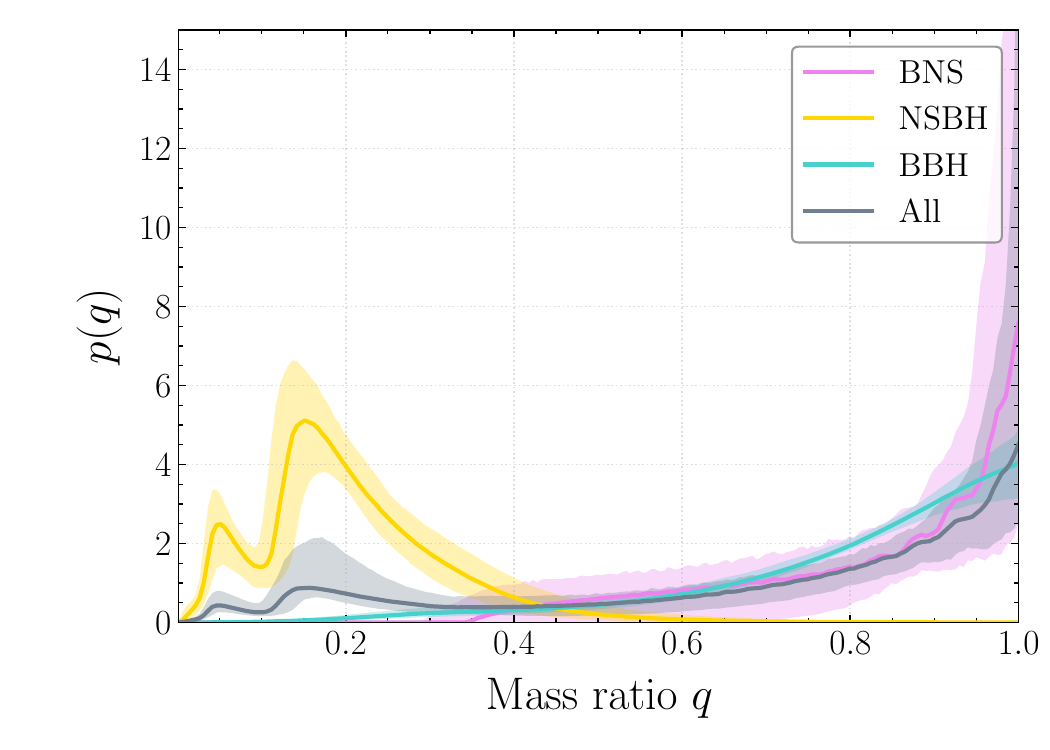}
    \caption{Posterior predictive mass-ratio distributions for the 2BPL2P mass distribution model (Eq.~\eqref{eq:BPL}) for binary neutron stars (BNSs), neutron star--black hole binaries (NSBHs), binary black holes (BBHs), and the combined population. Solid lines indicate the medians, and shaded bands represent the $90\%$ CIs.}
    \label{fig:q_distribution}
\end{minipage}
\end{figure}

In Figure \ref{fig:q_distribution}, we show the mass-ratio distributions for the subpopulations: BNS, NSBH, BBH, and the combined population. We find that the mass-ratio distribution for BNS and BBH prefer an equal mass configuration, consistent with \citet{mali2026guessworkgapimpactuncertainty}, while the NSBH subpopulation prefers unequal masses. Our inferred BNS and BBH mass-ratio distributions are consistent with previous population studies \citep{Ray:2025aqr, collaborationGWTC40PopulationProperties2025, theligoscientificcollaboration2026gwtc50observationssecondfourth}. 

We find a bimodal mass ratio distribution for NSBHs, which is expected given that most NSBHs have mass-ratios around 0.1, GW230529 has a higher mass-ratio~0.35, with the latter's impact on the inferred distribution amplified by its low detectability. Further investigation and astrophysical interpretation are ongoing.

\subsection{Comparison of Inferred Mass Distributions} \label{app:pm_comparison}
\begin{figure*}[htp]
\centering
\begin{minipage}{0.60\textwidth}
    \centering
    \includegraphics[width=\linewidth]{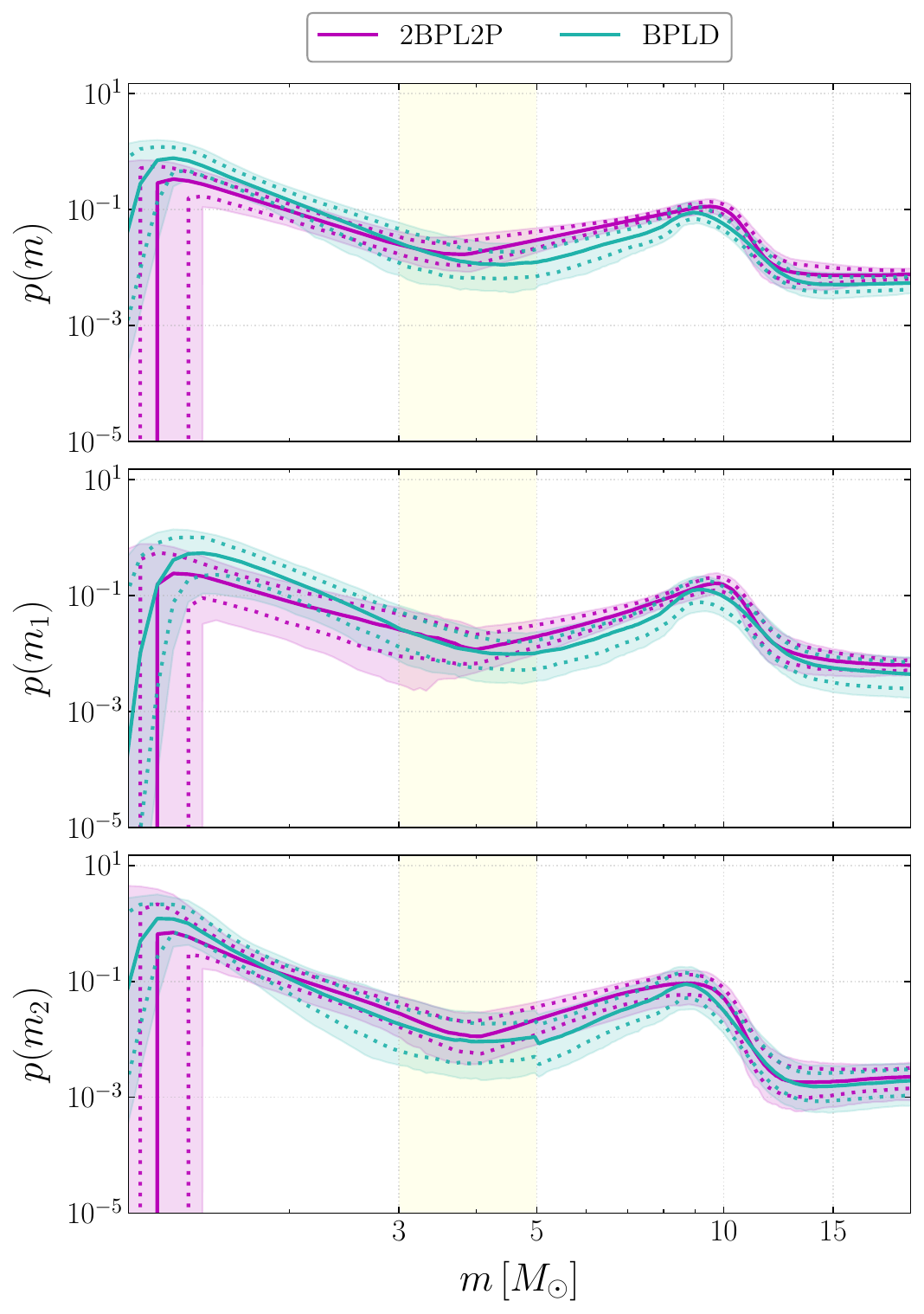}
    \caption{Posterior predictive mass distributions comparing the 2BPL2P (Eq.~\eqref{eq:BPL}) and broken power law + dip (BPLD) \citep{farahBridgingGapCategorizing2022, mali2026guessworkgapimpactuncertainty} mass distribution models. \textit{Top:} Combined remnant component mass distribution, $p(m)$. \textit{Middle:} Primary component mass distribution, $p(m_1)$. \textit{Bottom:} Secondary component mass distribution, $p(m_2)$. Solid lines indicate the medians, shaded bands represent the $90\%$ CIs, and dotted lines mark the $68\%$ CIs. The yellow shaded region highlights the $3$--$5\,M_\odot$ mass range.}
    \label{fig:ppd_comparison}
\end{minipage}
\end{figure*}

In Figure~\ref{fig:ppd_comparison}, we compare the component-mass PPDs obtained from the 2BPL2P mass distribution model against a broken power law + dip (BPLD) model that uses a notch filter to infer the dip between NS and BH regions \citep{fishbachPickyPartnersPairing2020,farahBridgingGapCategorizing2022, mali2026guessworkgapimpactuncertainty}. Following the NS peak, there is a sharp drop off in the rate density up to $m = 4.2^{+0.7}_{-1.2}\,M_\odot$ and a steeper rise to $\sim\!10 M_\odot$ for BPLD. This differs from the less-than-one-order-of-magnitude decline found in the 2BPL2P model for the NS-to-BH transition region at 68\% confidence, although current data cannot distinguish between the two models at 90\% credibility. In Figure \ref{fig:ppd_comparison}, $p(m_1)$ and $p(m_2)$ share similar features to the full spectrum PPD for both models. The sparsity of observational events in the low-mass region introduces measurement uncertainties, causing the population inference to become highly sensitive to modeling assumptions. Therefore, flexibility in model assumptions can quantitatively change the inferred shapes \citep{Ray:2025aqr}. We find a Bayes factor of $\sim\!100$ for the 2BPL2P model relative to the BPLD.%—likely due to our lower prior volume.
% \begin{figure}[htp]
% \centering
% \begin{minipage}{0.75\textwidth}
%     \centering
%     \includegraphics[width=\linewidth]{pm_overplot_fullpop_1684.pdf}
%     \caption{
%     
%     }
%     \label{fig:ppd_comparison}
% \end{minipage}
% \end{figure}

\subsection{Comparison of Remnant--Progenitor Mass Relations}
\begin{figure*}
\centering
\begin{minipage}{0.60\textwidth}
    \centering
    \includegraphics[width=0.97\textwidth]{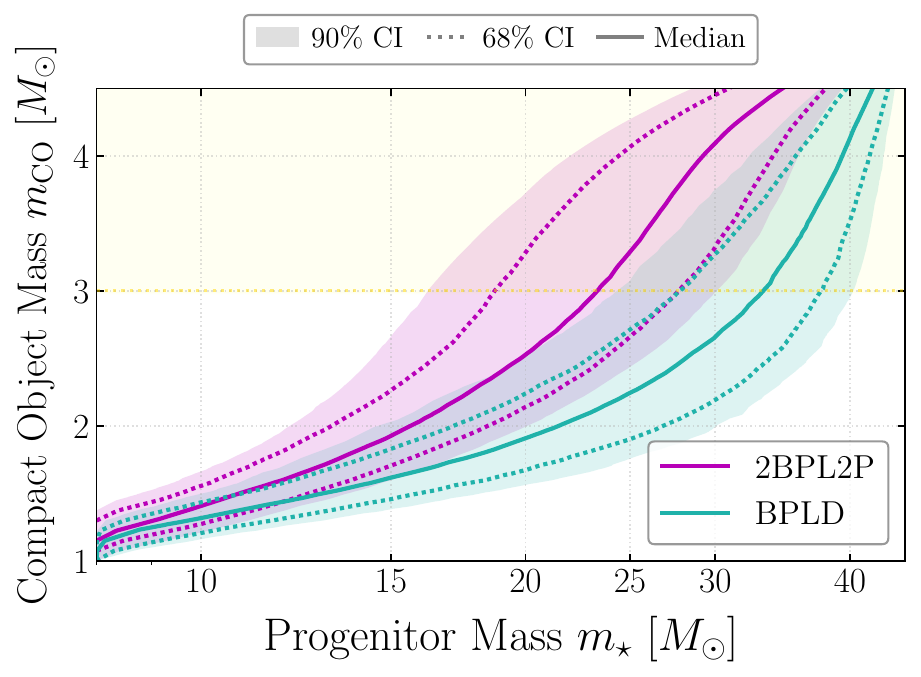}
    \includegraphics[width=0.97\textwidth]{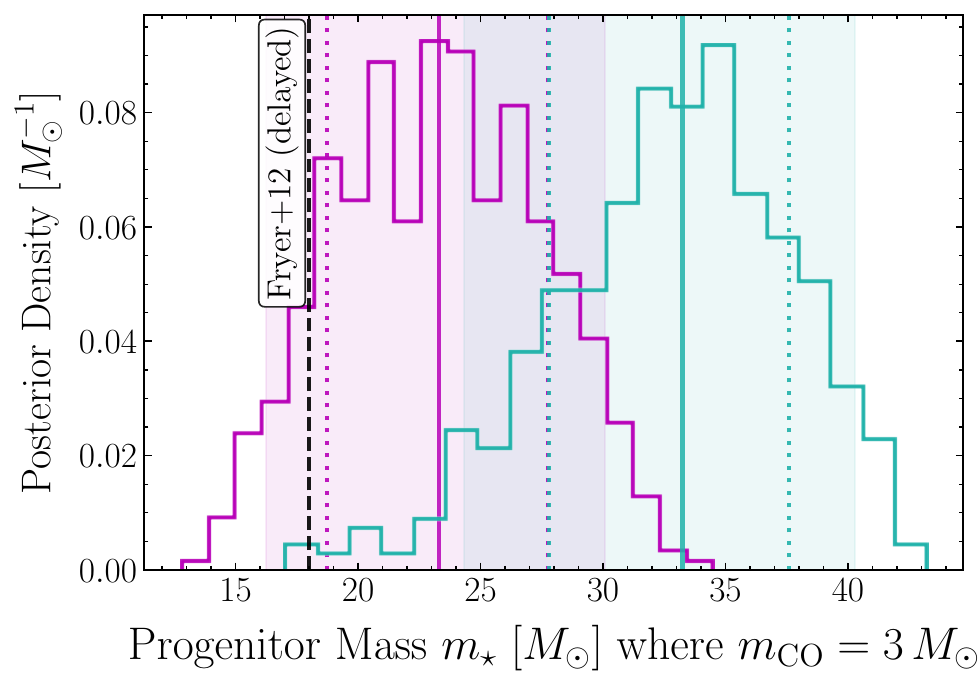}
    \caption{
    Empirical constraints on the remnant--progenitor relationship (\textit{top}), obtained by transforming the inferred mass distributions in Figure~\ref{fig:ppd_comparison} using Eq.~\eqref{remnant-progenitor}, and the posterior distributions of the critical progenitor mass, $m_{\star, \rm crit}$ (\textit{bottom}) for the 2BPL2P and BPLD population models. We adopt fiducial progenitor integration bounds of $[8,45]\,M_\odot$ and a progenitor mass function slope of $\alpha=1.35$ for both models. Solid lines indicate the medians, shaded bands represent the $90\%$ CIs, and dotted lines mark the $68\%$ CIs. The yellow shaded region highlights the $3$--$5\,M_\odot$ mass range. The vertical dashed line marks the minimum progenitor mass for BH formation ($18\,M_\odot$) predicted by the delayed explosion prescription of \citet{Fryer_2012} at solar metallicity, which we use as a theoretical estimate of $m_{\star, \rm crit}$.}
    \label{fig:progenitor_mapping_comparison}
\end{minipage}
\end{figure*}
Using the methods derived in Section \ref{2.2}, we obtain the empirical remnant--progenitor relationships from the inferred mass distributions, shown in Figure \ref{fig:progenitor_mapping_comparison}. The inferred relationships differ beyond their $68\%$ CIs. We infer a critical progenitor mass of $m_{\star, \rm crit} = 23.3^{+6.8}_{-7.1} M_\odot$ for the 2BPL2P model and $m_{\star, \rm crit} = 33.2^{+7.1}_{-8.9}$ $M_\odot$ for the BPLD model, with uncertainties corresponding to $90\%$ CIs. For comparison, we plot the minimum progenitor mass for BH formation of $18\,M_\odot$ predicted by the delayed explosion prescription of \citet{Fryer_2012} at solar metallicity. This theoretical estimate of $m_{\star, \rm crit}$ lies within the inferred $90\%$ CI for 2BPL2P but outside that for BPLD. The data decisively favor the 2BPL2P model (Bayes factor $\sim\!100$ relative to BPLD). Although the delayed prescription of \citet{Fryer_2012} lies outside the corresponding CI for the BPLD model, current data cannot distinguish between the two prescriptions under the preferred population model. As the catalog of low-mass mergers grows and uncertainties in the NS-to-BH transition diminish, the remnant--progenitor relationship will provide an increasingly stringent quantitative test of explosion mechanisms.

\subsection{Hyperparameter Constraints}

The hyperparameters used in the 2BPL2P model are summarized in Table \ref{tab:hyperpriors}. The categorization of the parameters corresponds to the function within the model. For the NS-to-BH transition, $m_{\rm low}$ marks the local minimum between the NS and the low-mass BH component of the mass distribution model. The hyperparameters and priors used for the BPLD model are adopted from \citet{mali2026guessworkgapimpactuncertainty, theligoscientificcollaboration2026gwtc50observationssecondfourth}. 

\begin{deluxetable}{lllrl}
\tablecaption{Summary of the 2BPL2P mass population hyperparameters, priors and inferred posteriors. Posterior values are reported as medians with 
90\% equal-tailed CIs. Here $\mathcal{U}(a,b)$ denotes a uniform distribution on the interval $[a,b]$.}
\label{tab:hyperpriors}

\tablehead{
\colhead{Category} &
\colhead{Parameter} &
\colhead{Prior} &
\colhead{Posterior} &
\colhead{Description}
}
\startdata
\multirow{5}{*}{BPL (NS--BH Transition)}
& $\alpha_{0}$ & $\mathcal{U}(-4,0)$ & $3.4^{+1.2}_{-0.5}$ & NS power law slope \\
& $\alpha_{1}$ & $\mathcal{U}(-8,10)$ & $-2.2^{+1.1}_{-1.1}$ & Bridge power law slope \\
& $m_{\rm min}$ & $\mathcal{U}(1,2.5)$ & $1.2^{+0.2}_{-0.2}$ & Minimum component mass \\
& $m_{\rm low}$ & $\mathcal{U}(1,4)$ & $3.6^{+0.4}_{-0.7}$ & NS-to-BH bridge transition mass \\
% \hline
% \multirow{2}{*}{NS--BH Transition (Bridge)}
& $m_{\rm p,BBH}$ & $\mathcal{U}(3,15)$ & $9.5^{+0.8}_{-0.8}$ & Location of the first BBH peak \\
\hline
\multirow{11}{*}{Black Hole (BH)}
& $\alpha_2$ & $\mathcal{U}(-6,6)$ & $-0.5^{+1.6}_{-1.8}$ & Low-mass BH power law slope \\
& $\alpha_3$ & $\mathcal{U}(-6,8)$ & $-3.0^{+1.5}_{-1.3}$ & High-mass BH power law slope \\
& $m_{\rm break}$ & $\delta(m_{\rm break}-\mu_{m,2})$ & -- & Power law break mass \\
& $m_{\rm max}$ & $300$ (fixed) & -- & Maximum component mass \\
& $\mu_{m,1}$ & $\delta(\mu_{m,1}-m_{\rm min,BBH})$ & -- & Lower Gaussian peak location \\
& $\sigma_{m,1}$ & $\mathcal{U}(0,10)$ & $0.9^{+0.6}_{-0.5}$ & Lower Gaussian peak width \\
& $\lambda_0$ & $\mathrm{Dirichlet}$ & $0.4^{+0.3}_{-0.2}$ & Lower Gaussian mixing fraction \\
& $\mu_{m,2}$ & $\mathcal{U}(25,60)$ & $29.5^{+3.3}_{-3.5}$ & High-mass Gaussian peak location \\
& $\sigma_{m,2}$ & $\mathcal{U}(0,10)$ & $7.2^{+2.5}_{-4.7}$ & Higher Gaussian peak width \\
& $\lambda_1$ & $\mathrm{Dirichlet}$ & $0.5^{+0.2}_{-0.2}$ & Upper Gaussian mixing fraction \\
% & $(\lambda_0,\lambda_1,\lambda_2)$ & $\mathrm{Dirichlet}(1,1,1)$ & ($0.44^{+0.15}_{-0.15}$, $0.35^{+0.08}_{-0.10}, []) & BH mixture fractions \\
% & $\delta_{m,1}$ & $\mathcal{U}(0,10)$ & [empty] & Low-mass smoothing scale \\
% & $\delta_{m,2}$ & $\mathcal{U}(0,10)$ & [empty] & High-mass smoothing scale \\
\hline
\multirow{5}{*}{Pairing Function}
& $\beta$ & $\mathcal{U}(-18,18)$ & $-7.6^{+19.0}_{-9.3}$ & Mass-ratio power law slope \\
& $\mu_{1}$ & $\mathcal{U}(0.01,0.4)$ & $0.2^{+0.2}_{-0.2}$ & First Gaussian pairing mean \\
& $\sigma_{1}$ & $\mathcal{U}(0.01,2.0)$ & $1.1^{+0.8}_{-0.9}$ & First Gaussian pairing width \\
& $\mu_{2}$ & $\mathcal{U}(0.01,2.5)$ & $1.8^{+0.6}_{-0.7}$ & Second Gaussian pairing mean \\
& $\sigma_{2}$ & $\mathcal{U}(0.01,2.0)$ & $0.5^{+0.2}_{-0.2}$ & Second Gaussian pairing width \\
\enddata
\tablecomments{The mixing fractions follow a joint Dirichlet prior, $(\lambda_0,\lambda_1,\lambda_2) \sim \mathrm{Dirichlet}(1,1,1)$, where $\lambda_2=1-\lambda_0-\lambda_1$. The first and second pairing function Gaussians are truncated to $q \in [m_{\rm min}/m_1,1]$ and $q \in [m_{\rm low}/m_1,1]$, respectively.}
\end{deluxetable}

\clearpage
\bibliography{references}{}

@article{Ray:2025aqr,
    author = "Ray, Anarya and Farr, Will M. and Kalogera, Vassiliki",
    title = "{Hiding out at the Low End: No Gap and a Peak in the Black-hole Mass Spectrum}",
    eprint = "2507.09099",
    archivePrefix = "arXiv",
    primaryClass = "astro-ph.HE",
    doi = "10.3847/1538-4357/ae581e",
    journal = "Astrophys. J.",
    volume = "1002",
    number = "1",
    pages = "105",
    year = "2026"
}

@article{Schneider2023Bimodal,
    author = "Schneider, Fabian R. N. and Podsiadlowski, Philipp and Laplace, Eva",
    title = "{Bimodal Black Hole Mass Distribution and Chirp Masses of Binary Black Hole Mergers}",
    eprint = "2305.02380",
    archivePrefix = "arXiv",
    primaryClass = "astro-ph.HE",
    doi = "10.3847/2041-8213/acd77a",
    journal = "Astrophys. J. Lett.",
    volume = "950",
    number = "2",
    pages = "L9",
    year = "2023"
}

@misc{Willcox2025Bimodal,
    author = "Willcox, R. and Schneider, F. R. N. and Laplace, E. and Podsiadlowski, Ph. and Maltsev, K. and Mandel, I. and Marchant, P. and Sana, H. and Li, T. and Hertog, T.",
    title = "{New gravitational-wave data support a bimodal black-hole mass distribution}",
    eprint = "2508.20787",
    archivePrefix = "arXiv",
    primaryClass = "astro-ph.HE",
    month = "8",
    year = "2025"
}

@article{GalaudageLamberts2025,
    author = "Galaudage, Shanika and Lamberts, Astrid",
    title = "{Compactness peaks: An astrophysical interpretation of the mass distribution of merging binary black holes}",
    eprint = "2407.17561",
    archivePrefix = "arXiv",
    primaryClass = "astro-ph.HE",
    doi = "10.1051/0004-6361/202451654",
    journal = "Astron. Astrophys.",
    volume = "694",
    pages = "A186",
    year = "2025"
}

@misc{Galaudage:2026opk,
    author = "Galaudage, Shanika",
    title = "{Compactness Peaks and Subpopulations: Probing Stellar Physics and Formation Channels of Merging Binary Black Holes}",
    eprint = "2605.25994",
    archivePrefix = "arXiv",
    primaryClass = "astro-ph.HE",
    month = "5",
    year = "2026"
}

@article{Legred2026FailedSupernovae,
    author = "Legred, Isaac and Golomb, Jacob and Chatziioannou, Katerina",
    title = "{Low-mass failed supernovae and the 10M{\ensuremath{\odot}} peak in the merging black hole mass distribution}",
    eprint = "2604.01420",
    archivePrefix = "arXiv",
    primaryClass = "astro-ph.HE",
    doi = "10.1103/mnzq-w1b5",
    journal = "Phys. Rev. D",
    volume = "114",
    number = "10",
    pages = "103023",
    year = "2026"
}

@article{Patton2022,
    author = "Patton, Rachel A. and Sukhbold, Tuguldur and Eldridge, J. J.",
    title = "{Comparing compact object distributions from mass- and presupernova core structure-based prescriptions}",
    eprint = "2106.05978",
    archivePrefix = "arXiv",
    primaryClass = "astro-ph.HE",
    doi = "10.1093/mnras/stab3797",
    journal = "Mon. Not. Roy. Astron. Soc.",
    volume = "511",
    number = "1",
    pages = "903--913",
    year = "2022"
}

@article{Loredo2002,
    author = "Loredo, Thomas J. and Lamb, Don Q.",
    title = "{Bayesian analysis of neutrinos observed from supernova SN-1987A}",
    eprint = "astro-ph/0107260",
    archivePrefix = "arXiv",
    doi = "10.1103/PhysRevD.65.063002",
    journal = "Phys. Rev. D",
    volume = "65",
    pages = "063002",
    year = "2002"
}

@article{Farr2015,
    author = "Farr, Will M. and Gair, Jonathan R. and Mandel, Ilya and Cutler, Curt",
    title = "{Counting And Confusion: Bayesian Rate Estimation With Multiple Populations}",
    eprint = "1302.5341",
    archivePrefix = "arXiv",
    primaryClass = "astro-ph.IM",
    doi = "10.1103/PhysRevD.91.023005",
    journal = "Phys. Rev. D",
    volume = "91",
    number = "2",
    pages = "023005",
    year = "2015"
}

@article{Mandel2019,
    author = "Mandel, Ilya and Farr, Will M. and Gair, Jonathan R.",
    title = "{Extracting distribution parameters from multiple uncertain observations with selection biases}",
    eprint = "1809.02063",
    archivePrefix = "arXiv",
    primaryClass = "physics.data-an",
    doi = "10.1093/mnras/stz896",
    journal = "Mon. Not. Roy. Astron. Soc.",
    volume = "486",
    number = "1",
    pages = "1086--1093",
    year = "2019"
}

@incollection{Vitale_2021,
    author = {Vitale, Salvatore and Gerosa, Davide and Farr, Will M. and Taylor, Stephen R.},
    title = {{Inferring the Properties of a Population of Compact Binaries in Presence of Selection Effects}},
    booktitle = {Handbook of Gravitational Wave Astronomy},
    editor = {Bambi, Cosimo and Katsanevas, Stavros and Kokkotas, Kostas D.},
    publisher = {Springer},
    address = {Singapore},
    pages = {1709--1768},
    year = {2022},
    doi = {10.1007/978-981-16-4306-4_45},
    eprint = {2007.05579},
    archivePrefix = {arXiv},
    primaryClass = {astro-ph.IM}
}

@article{Fryer2001,
    author = "Fryer, Chris L. and Kalogera, Vassiliki",
    title = "{Theoretical black hole mass distributions}",
    eprint = "astro-ph/9911312",
    archivePrefix = "arXiv",
    doi = "10.1086/321359",
    journal = "Astrophys. J.",
    volume = "554",
    pages = "548--560",
    year = "2001"
}

@article{mali2026guessworkgapimpactuncertainty,
    author = "Mali, Utkarsh and Essick, Reed",
    title = "{Impact of uncertainty in the compact binary population on source classification}",
    eprint = "2511.19393",
    archivePrefix = "arXiv",
    primaryClass = "astro-ph.HE",
    doi = "10.1103/w6gp-lgfk",
    journal = "Phys. Rev. D",
    volume = "113",
    number = "8",
    pages = "083013",
    year = "2026"
}

@article{Abbott2020ObservingScenarios,
    author = "Abbott, B. P. and others",
    collaboration = "KAGRA, LIGO Scientific, Virgo",
    title = "{Prospects for observing and localizing gravitational-wave transients with Advanced LIGO, Advanced Virgo and KAGRA}",
    eprint = "1304.0670",
    archivePrefix = "arXiv",
    primaryClass = "gr-qc",
    reportNumber = "LIGO-P1200087, VIR-0288A-12, JGW-P1808427",
    doi = "10.1007/s41114-020-00026-9",
    journal = "Living Rev. Rel.",
    volume = "19",
    pages = "1",
    year = "2016"
}

@article{LVK2024GW230529,
    author = "Abac, A. G. and others",
    collaboration = "LIGO Scientific, KAGRA, VIRGO",
    title = "{Observation of Gravitational Waves from the Coalescence of a $2.5$--$4.5\,M_{\odot}$ Compact Object and a Neutron Star}",
    eprint = "2404.04248",
    archivePrefix = "arXiv",
    primaryClass = "astro-ph.HE",
    reportNumber = "LIGO-P2300352",
    doi = "10.3847/2041-8213/ad5beb",
    journal = "Astrophys. J. Lett.",
    volume = "970",
    number = "2",
    pages = "L34",
    year = "2024"
}

@article{Maltsev2025Explodability,
    author = "Maltsev, K. and Schneider, F. R. N. and Mandel, I. and Mueller, B. and Heger, A. and Roepke, F. K. and Laplace, E.",
    title = "{Explodability criteria for the neutrino-driven supernova mechanism}",
    eprint = "2503.23856",
    archivePrefix = "arXiv",
    primaryClass = "astro-ph.SR",
    doi = "10.1051/0004-6361/202554931",
    journal = "Astron. Astrophys.",
    volume = "700",
    pages = "A20",
    year = "2025"
}

@article{Heinzel2025Correlations,
    author = "Heinzel, Jack and Mould, Matthew and Vitale, Salvatore",
    title = "{Nonparametric analysis of correlations in the binary black hole population with LIGO-Virgo-KAGRA data}",
    eprint = "2406.16844",
    archivePrefix = "arXiv",
    primaryClass = "astro-ph.HE",
    doi = "10.1103/PhysRevD.111.L061305",
    journal = "Phys. Rev. D",
    volume = "111",
    number = "6",
    pages = "L061305",
    year = "2025"
}

@article{Pejcha2012,
    author = "Pejcha, Ondrej and Thompson, Todd A. and Kochanek, Christopher S.",
    title = "{The observed neutron star mass distribution as a probe of the supernova explosion mechanism}",
    eprint = "1204.5478",
    archivePrefix = "arXiv",
    primaryClass = "astro-ph.SR",
    doi = "10.1111/j.1365-2966.2012.21369.x",
    journal = "Mon. Not. Roy. Astron. Soc.",
    volume = "424",
    pages = "1570",
    year = "2012"
}

@article{Raithel2018,
    author = {Raithel, Carolyn A. and Sukhbold, Tuguldur and {\"O}zel, Feryal},
    title = "{Confronting Models of Massive Star Evolution and Explosions with Remnant Mass Measurements}",
    eprint = "1712.00021",
    archivePrefix = "arXiv",
    primaryClass = "astro-ph.HE",
    doi = "10.3847/1538-4357/aab09b",
    journal = "Astrophys. J.",
    volume = "856",
    number = "1",
    pages = "35",
    year = "2018"
}

@article{Fishbach2018,
    author = "Fishbach, Maya and Holz, Daniel E. and Farr, Will M.",
    title = "{Does the Black Hole Merger Rate Evolve with Redshift?}",
    eprint = "1805.10270",
    archivePrefix = "arXiv",
    primaryClass = "astro-ph.HE",
    doi = "10.3847/2041-8213/aad800",
    journal = "Astrophys. J. Lett.",
    volume = "863",
    number = "2",
    pages = "L41",
    year = "2018"
}

@misc{theligoscientificcollaboration2026gwtc50observationssecondfourth,
    author = "Abac, A. G. and others",
    collaboration = "LIGO Scientific, VIRGO, KAGRA",
    title = "{GWTC-5.0: Observations from the Second Part of the Fourth LIGO-Virgo-KAGRA Observing Run and Updates to the Gravitational-Wave Transient Catalog}",
    eprint = "2605.27225",
    archivePrefix = "arXiv",
    primaryClass = "gr-qc",
    reportNumber = "LIGO-P2600152",
    month = "5",
    year = "2026"
}

@article{talbot2024gwpopulationhardwareagnosticpopulation,
    author = "Talbot, Colm and Farah, Amanda and Galaudage, Shanika and Golomb, Jacob and Tong, Hui",
    title = "{GWPopulation: Hardware agnostic population inference for compact binaries and beyond}",
    eprint = "2409.14143",
    archivePrefix = "arXiv",
    primaryClass = "astro-ph.IM",
    doi = "10.21105/joss.07753",
    journal = "J. Open Source Softw.",
    volume = "10",
    number = "109",
    pages = "7753",
    year = "2025"
}

@article{Fryer_2012,
    author = "Fryer, Chris L. and Belczynski, Krzysztof and Wiktorowicz, Grzegorz and Dominik, Michal and Kalogera, Vicky and Holz, Daniel E.",
    title = "{Compact Remnant Mass Function: Dependence on the Explosion Mechanism and Metallicity}",
    eprint = "1110.1726",
    archivePrefix = "arXiv",
    primaryClass = "astro-ph.SR",
    reportNumber = "LA-UR-11-02622",
    doi = "10.1088/0004-637X/749/1/91",
    journal = "Astrophys. J.",
    volume = "749",
    pages = "91",
    year = "2012"
}

@article{collaborationGWTC40PopulationProperties2025,
    author = "Abac, A. G. and others",
    collaboration = "LIGO Scientific, VIRGO, Virgo,, KAGRA",
    title = "{GWTC-4.0: Population Properties of Merging Compact Binaries}",
    eprint = "2508.18083",
    archivePrefix = "arXiv",
    primaryClass = "astro-ph.HE",
    reportNumber = "LIGO-P2400004",
    doi = "10.3847/2041-8213/ae771e",
    journal = "Astrophys. J. Lett.",
    volume = "1005",
    number = "2",
    pages = "L51",
    year = "2026"
}

@article{Mandel_2022,
    author = "Mandel, Ilya and Farmer, Alison",
    title = "{Merging stellar-mass binary black holes}",
    eprint = "1806.05820",
    archivePrefix = "arXiv",
    primaryClass = "astro-ph.HE",
    doi = "10.1016/j.physrep.2022.01.003",
    journal = "Phys. Rept.",
    volume = "955",
    pages = "1--24",
    year = "2022"
}

@article{van_Son_2022,
    author = "van Son, L. A. C. and de Mink, S. E. and Renzo, M. and Justham, S. and Zapartas, E. and Breivik, K. and Callister, T. and Farr, W. M. and Conroy, C.",
    title = "{No Peaks without Valleys: The Stable Mass Transfer Channel for Gravitational-wave Sources in Light of the Neutron Star{\textendash}Black Hole Mass Gap}",
    eprint = "2209.13609",
    archivePrefix = "arXiv",
    primaryClass = "astro-ph.HE",
    doi = "10.3847/1538-4357/ac9b0a",
    journal = "Astrophys. J.",
    volume = "940",
    number = "2",
    pages = "184",
    year = "2022"
}

@article{Ye_2026,
    author = "Ye, Claire S. and Fishbach, Maya and Kremer, Kyle and Reina-Campos, Marta",
    title = "{Mass Distribution of Binary Black Hole Mergers from Young and Old Dense Star Clusters}",
    eprint = "2507.07183",
    archivePrefix = "arXiv",
    primaryClass = "astro-ph.HE",
    doi = "10.3847/1538-4357/ae317f",
    journal = "Astrophys. J.",
    volume = "997",
    number = "2",
    pages = "267",
    year = "2026"
}

@article{farahBridgingGapCategorizing2022,
    author = "Farah, Amanda M. and Fishbach, Maya and Essick, Reed and Holz, Daniel E. and Galaudage, Shanika",
    title = "{Bridging the Gap: Categorizing Gravitational-wave Events at the Transition between Neutron Stars and Black Holes}",
    eprint = "2111.03498",
    archivePrefix = "arXiv",
    primaryClass = "astro-ph.HE",
    doi = "10.3847/1538-4357/ac5f03",
    journal = "Astrophys. J.",
    volume = "931",
    number = "2",
    pages = "108",
    year = "2022"
}

@article{siegel2023investigatinglowermassgap,
    author = "Siegel, Jared C. and others",
    title = "{Investigating the Lower Mass Gap with Low-mass X-Ray Binary Population Synthesis}",
    eprint = "2209.06844",
    archivePrefix = "arXiv",
    primaryClass = "astro-ph.HE",
    doi = "10.3847/1538-4357/ace9d9",
    journal = "Astrophys. J.",
    volume = "954",
    number = "2",
    pages = "212",
    year = "2023"
}

@article{Casares_2013,
    author = "Casares, J. and Jonker, P. G.",
    title = "{Mass Measurements of Stellar and Intermediate Mass Black-Holes}",
    eprint = "1311.5118",
    archivePrefix = "arXiv",
    primaryClass = "astro-ph.HE",
    doi = "10.1007/s11214-013-0030-6",
    journal = "Space Sci. Rev.",
    volume = "183",
    number = "1-4",
    pages = "223--252",
    year = "2014"
}

@article{Gerosa_2024,
    author = "Gerosa, Davide and Bellotti, Malvina",
    title = "{Quick recipes for gravitational-wave selection effects}",
    eprint = "2404.16930",
    archivePrefix = "arXiv",
    primaryClass = "astro-ph.HE",
    doi = "10.1088/1361-6382/ad4509",
    journal = "Class. Quant. Grav.",
    volume = "41",
    number = "12",
    pages = "125002",
    year = "2024"
}

@article{Sukhbold2016,
    author = "Sukhbold, Tuguldur and Ertl, T. and Woosley, S. E. and Brown, Justin M. and Janka, H. -T.",
    title = "{Core-Collapse Supernovae from 9 to 120 Solar Masses Based on Neutrino-powered Explosions}",
    eprint = "1510.04643",
    archivePrefix = "arXiv",
    primaryClass = "astro-ph.HE",
    doi = "10.3847/0004-637X/821/1/38",
    journal = "Astrophys. J.",
    volume = "821",
    number = "1",
    pages = "38",
    year = "2016"
}

@article{patton2020,
    author = "Patton, Rachel A. and Sukhbold, Tuguldur",
    title = "{Towards a Realistic Explosion Landscape for Binary Population Synthesis}",
    eprint = "2005.03055",
    archivePrefix = "arXiv",
    primaryClass = "astro-ph.SR",
    doi = "10.1093/mnras/staa3029",
    journal = "Mon. Not. Roy. Astron. Soc.",
    volume = "499",
    number = "2",
    pages = "2803--2816",
    year = "2020"
}

@INCOLLECTION{Mapelli_2021,
       author = {{Mapelli}, Michela},
        title = "{Formation Channels of Single and Binary Stellar-Mass Black Holes}",
    booktitle = {Handbook of Gravitational Wave Astronomy},
         year = 2021,
       editor = {{Bambi}, Cosimo and {Katsanevas}, Stavros and {Kokkotas}, Konstantinos D.},
          eid = {16},
        pages = {16},
          doi = {10.1007/978-981-15-4702-7_16-1},
    publisher = {Springer Singapore},
       adsurl = {https://scixplorer.org/abs/2021hgwa.bookE..16M}
}

@article{burrowsChannelsStellarmassBlack2025,
    author = "Burrows, Adam and Wang, Tianshu and Vartanyan, David",
    title = "{Channels of Stellar-mass Black Hole Formation}",
    eprint = "2412.07831",
    archivePrefix = "arXiv",
    primaryClass = "astro-ph.SR",
    doi = "10.3847/1538-4357/addd04",
    journal = "Astrophys. J.",
    volume = "987",
    number = "2",
    pages = "164",
    year = "2025"
}

@article{farahTwoKindComparing2024,
    author = "Farah, Amanda M. and Fishbach, Maya and Holz, Daniel E.",
    title = "{Two of a Kind: Comparing Big and Small Black Holes in Binaries with Gravitational Waves}",
    eprint = "2308.05102",
    archivePrefix = "arXiv",
    primaryClass = "astro-ph.HE",
    doi = "10.3847/1538-4357/ad0558",
    journal = "Astrophys. J.",
    volume = "962",
    number = "1",
    pages = "69",
    year = "2024"
}

@article{fishbachPickyPartnersPairing2020,
    author = "Fishbach, Maya and Holz, Daniel E.",
    title = "{Picky Partners: The Pairing of Component Masses in Binary Black Hole Mergers}",
    eprint = "1905.12669",
    archivePrefix = "arXiv",
    primaryClass = "astro-ph.HE",
    reportNumber = "LIGO-P1900156",
    doi = "10.3847/2041-8213/ab7247",
    journal = "Astrophys. J. Lett.",
    volume = "891",
    number = "1",
    pages = "L27",
    year = "2020"
}

@article{KAGRA:2021duu,
    author = "Abbott, R. and others",
    collaboration = "KAGRA, VIRGO, LIGO Scientific",
    title = "{Population of Merging Compact Binaries Inferred Using Gravitational Waves through GWTC-3}",
    eprint = "2111.03634",
    archivePrefix = "arXiv",
    primaryClass = "astro-ph.HE",
    reportNumber = "LIGO-P2100239 ; Data release: https://zenodo.org/record/5655785, LIGO-P2100239",
    doi = "10.1103/PhysRevX.13.011048",
    journal = "Phys. Rev. X",
    volume = "13",
    number = "1",
    pages = "011048",
    year = "2023"
}

@misc{ligo_scientific_collaboration_and_virgo_2026_20348004,
  author       = {{LIGO Scientific Collaboration} and {Virgo Collaboration} and {KAGRA Collaboration}},
  title        = {GWTC-5.0: Candidate data release},
  month        = may,
  year         = 2026,
  publisher    = {Zenodo},
  doi          = {10.5281/zenodo.20348004},
  url          = {https://doi.org/10.5281/zenodo.20348004},
}

@misc{Essick2022,
    author = "Essick, Reed and Farr, Will",
    title = "{Precision Requirements for Monte Carlo Sums within Hierarchical Bayesian Inference}",
    eprint = "2204.00461",
    archivePrefix = "arXiv",
    primaryClass = "astro-ph.IM",
    month = "4",
    year = "2022"
}

@article{Farr_2019,
    author = "Farr, Will M.",
    title = "{Accuracy Requirements for Empirically-Measured Selection Functions}",
    eprint = "1904.10879",
    archivePrefix = "arXiv",
    primaryClass = "astro-ph.IM",
    doi = "10.3847/2515-5172/ab1d5f",
    journal = "Research Notes of the AAS",
    volume = "3",
    number = "5",
    pages = "66",
    year = "2019"
}

@article{10.1093/mnras/stad2968,
    author = "Talbot, Colm and Golomb, Jacob",
    title = "{Growing pains: understanding the impact of likelihood uncertainty on hierarchical Bayesian inference for gravitational-wave astronomy}",
    eprint = "2304.06138",
    archivePrefix = "arXiv",
    primaryClass = "astro-ph.IM",
    doi = "10.1093/mnras/stad2968",
    journal = "Mon. Not. Roy. Astron. Soc.",
    volume = "526",
    number = "3",
    pages = "3495--3503",
    year = "2023"
}

@article{Rauf:2024gjz,
    author = "Rauf, Liana and Howlett, Cullan and Stevenson, Simon and Riley, Jeff and Willcox, Reinhold",
    title = "{A trifecta of modelling tools: a Bayesian binary black hole model selection combining population synthesis and galaxy formation models}",
    eprint = "2406.11885",
    archivePrefix = "arXiv",
    primaryClass = "astro-ph.HE",
    doi = "10.1093/mnras/stae2288",
    journal = "Mon. Not. Roy. Astron. Soc.",
    volume = "534",
    number = "4",
    pages = "3506--3539",
    year = "2024"
}

@article{Fishbach:2020ryj,
    author = "Fishbach, Maya and Essick, Reed and Holz, Daniel E.",
    title = "{Does Matter Matter? Using the mass distribution to distinguish neutron stars and black holes}",
    eprint = "2006.13178",
    archivePrefix = "arXiv",
    primaryClass = "astro-ph.HE",
    reportNumber = "LIGO-P2000202",
    doi = "10.3847/2041-8213/aba7b6",
    journal = "Astrophys. J. Lett.",
    volume = "899",
    pages = "L8",
    year = "2020"
}

@article{Ye:2022qoe,
    author = "Ye, Christine and Fishbach, Maya",
    title = "{Inferring the Neutron Star Maximum Mass and Lower Mass Gap in Neutron Star{\textendash}Black Hole Systems with Spin}",
    eprint = "2202.05164",
    archivePrefix = "arXiv",
    primaryClass = "astro-ph.HE",
    doi = "10.3847/1538-4357/ac7f99",
    journal = "Astrophys. J.",
    volume = "937",
    number = "2",
    pages = "73",
    year = "2022"
}

@article{Willcox:2025poh,
    author = "Willcox, Reinhold and Schneider, Fabian R. N. and Laplace, Eva and Podsiadlowski, Philipp and Maltsev, Kiril and Mandel, Ilya and Marchant, Pablo and Sana, Hugues and Li, Tjonnie G. F. and Hertog, Thomas",
    title = "{Good things always come in 3s: Trimodality in the binary black-hole chirp-mass distribution supports bimodal black-hole formation}",
    eprint = "2510.07573",
    archivePrefix = "arXiv",
    primaryClass = "astro-ph.SR",
    doi = "10.1051/0004-6361/202557611",
    journal = "Astron. Astrophys.",
    volume = "714",
    pages = "A314",
    year = "2026"
}

@misc{LIGOScientific:2026ctl,
    author = "Abac, A. G. and others",
    collaboration = "LIGO Scientific, VIRGO, KAGRA",
    title = "{GWTC-5.0: Population Properties of Merging Compact Binaries}",
    eprint = "2605.27226",
    archivePrefix = "arXiv",
    primaryClass = "astro-ph.HE",
    reportNumber = "LIGO-P2600045",
    month = "5",
    year = "2026"
}

@article{LIGOScientific:2020zkf,
    author = "Abbott, R. and others",
    collaboration = "LIGO Scientific, Virgo",
    title = "{GW190814: Gravitational Waves from the Coalescence of a 23 Solar Mass Black Hole with a 2.6 Solar Mass Compact Object}",
    eprint = "2006.12611",
    archivePrefix = "arXiv",
    primaryClass = "astro-ph.HE",
    reportNumber = "LIGO-P190814",
    doi = "10.3847/2041-8213/ab960f",
    journal = "Astrophys. J. Lett.",
    volume = "896",
    number = "2",
    pages = "L44",
    year = "2020"
}

@article{Biscoveanu2023,
    author = {Biscoveanu, Sylvia and Landry, Philippe and Vitale, Salvatore},
    title = {Population properties and multimessenger prospects of neutron star--black hole mergers following {GWTC-3}},
    journal = {Mon. Not. Roy. Astron. Soc.},
    volume = {518},
    number = {4},
    pages = {5298--5312},
    year = {2023},
    doi = {10.1093/mnras/stac3052},
    eprint = {2207.01568},
    archivePrefix = {arXiv},
    primaryClass = {astro-ph.HE}
}

@article{Sridhar2025,
    author = {Sridhar, Omkar and Ray, Anarya and Kalogera, Vicky},
    title = {Characterizing Binary Black Hole Subpopulations in {GWTC-4} with Binned Gaussian Processes: On the Origins of the $35 M_{\odot}$ Peak},
    journal = {Astrophys. J. Lett.},
    volume = {1005},
    pages = {L54},
    year = {2026},
    doi = {10.3847/2041-8213/ae8011},
    eprint = {2511.22093},
    archivePrefix = {arXiv},
    primaryClass = {astro-ph.HE}
}

@article{Ray2026Subpop,
    author = {Ray, Anarya and Mukherjee, Shirsha and Zevin, Michael and Kalogera, Vicky},
    title = {On the Astrophysical Origin of Binary Black Hole Subpopulations: A Tale of Three Channels?},
    journal = {Astrophys. J. Lett.},
    volume = {1005},
    number = {2},
    pages = {L55},
    year = {2026},
    doi = {10.3847/2041-8213/ae80cb},
    eprint = {2603.17987},
    archivePrefix = {arXiv},
    primaryClass = {astro-ph.HE}
}

@article{Fryer_2022,
    author = {Fryer, Chris L. and Olejak, Aleksandra and Belczynski, Krzysztof},
    title = {The Effect of Supernova Convection On Neutron Star and Black Hole Masses},
    journal = {The Astrophysical Journal},
    volume = {931},
    number = {2},
    pages = {94},
    year = {2022},
    doi = {10.3847/1538-4357/ac6ac9},
    eprint = {2204.13025},
    archivePrefix = {arXiv},
    primaryClass = {astro-ph.HE}
}

@article{Mandel_2020,
    author = {Mandel, Ilya and M{\"u}ller, Bernhard},
    title = {Simple recipes for compact remnant masses and natal kicks},
    journal = {Monthly Notices of the Royal Astronomical Society},
    volume = {499},
    number = {3},
    pages = {3214--3221},
    year = {2020},
    doi = {10.1093/mnras/staa3043},
    eprint = {2006.08360},
    archivePrefix = {arXiv},
    primaryClass = {astro-ph.HE}
}

@article{Wang2024G3425,
    author = "Wang, Song and others",
    title = "{A potential mass-gap black hole in a wide binary with a circular orbit}",
    eprint = "2409.06352",
    archivePrefix = "arXiv",
    primaryClass = "astro-ph.SR",
    doi = "10.1038/s41550-024-02359-9",
    journal = "Nature Astron.",
    volume = "8",
    number = "12",
    pages = "1583--1591",
    year = "2024"
}

@ARTICLE{Essick2025PhRvD.112j2001E,
       author = {{Essick}, Reed and {Coughlin}, Michael W. and {Zevin}, Michael and {Chatterjee}, Deep and {Clarke}, Teagan A. and {Colloms}, Storm and {Mali}, Utkarsh and {Miller}, Simona and {Steinle}, Nathan and {Baral}, Pratyusava and et al.},
        title = "{Compact binary coalescence sensitivity estimates with injection campaigns during the LIGO-Virgo-KAGRA Collaborations' fourth observing run}",
      journal = {\prd},
         year = 2025,
        month = nov,
       volume = {112},
       number = {10},
          eid = {102001},
        pages = {102001},
          doi = {10.1103/44x3-hv3y},
archivePrefix = {arXiv},
       eprint = {2508.10638},
 primaryClass = {gr-qc},
       adsurl = {https://scixplorer.org/abs/2025PhRvD.112j2001E}
}

@article{bilby_paper,
    author = "Ashton, Gregory and others",
    title = "{BILBY: A user-friendly Bayesian inference library for gravitational-wave astronomy}",
    eprint = "1811.02042",
    archivePrefix = "arXiv",
    primaryClass = "astro-ph.IM",
    doi = "10.3847/1538-4365/ab06fc",
    journal = "Astrophys. J. Suppl.",
    volume = "241",
    number = "2",
    pages = "27",
    year = "2019"
}

@article{kagra-detector,
  title = {Overview of {{KAGRA}}: {{KAGRA}} Science},
  author = {Akutsu, T and Ando, M and Arai, K and Arai, Y and Araki, S and Araya, A and Aritomi, N and Asada, H and Aso, Y and Bae, S and Bae, Y and Baiotti, L and Bajpai, R and Barton, M A and Cannon, K and Cao, Z and Capocasa, E and Chan, M and Chen, C and Chen, K and Chen, Y and Chiang, C -Y and Chu, H and Chu, Y -K and Eguchi, S and Enomoto, Y and Flaminio, R and Fujii, Y and Fujikawa, F and Fukunaga, M and Fukushima, M and Gao, D and Ge, G and Ha, S and Hagiwara, A and Haino, S and Han, W -B and Hasegawa, K and Hattori, K and Hayakawa, H and Hayama, K and Himemoto, Y and Hiranuma, Y and Hirata, N and Hirose, E and Hong, Z and Hsieh, B H and Huang, C -Z and Huang, H -Y and Huang, P and Huang, Y and Huang, Y -C and Hui, D C Y and Ide, S and Ikenoue, B and Imam, S and Inayoshi, K and Inoue, Y and Ioka, K and Ito, K and Itoh, Y and Izumi, K and Jeon, C and Jin, H -B and Jung, K and Jung, P and Kaihotsu, K and Kajita, T and Kakizaki, M and Kamiizumi, M and Kanda, N and Kang, G and Kashiyama, K and Kawaguchi, K and Kawai, N and Kawasaki, T and Kim, C and Kim, J and Kim, J C and Kim, W S and Kim, Y -M and Kimura, N and Kita, N and Kitazawa, H and Kojima, Y and Kokeyama, K and Komori, K and Kong, A K H and Kotake, K and Kozakai, C and Kozu, R and Kumar, R and Kume, J and Kuo, C and Kuo, H -S and Kuromiya, Y and Kuroyanagi, S and Kusayanagi, K and Kwak, K and Lee, H K and Lee, H W and Lee, R and Leonardi, M and Li, K L and Li, T G F and Lin, C -Y and Lin, F -K and Lin, F -L and Lin, H L and Lin, L C -C and Liu, G C and Luo, L -W and Majorana, E and Marchio, M and Michimura, Y and Mio, N and Miyakawa, O and Miyamoto, A and Miyazaki, Y and Miyo, K and Miyoki, S and Mori, Y and Morisaki, S and Moriwaki, Y and Nagano, K and Nagano, S and Nakamura, K and Nakano, H and Nakano, M and Nakashima, R and Nakayama, Y and Narikawa, T and Naticchioni, L and Negishi, R and Nguyen Quynh, L and Ni, W -T and Nishizawa, A and Nozaki, S and Obuchi, Y and Ogaki, W and Oh, J J and Oh, K and Oh, S H and Ohashi, M and Ohishi, N and Ohkawa, M and Ohta, H and Okutani, Y and Okutomi, K and Oohara, K and Ooi, C P and Oshino, S and Otabe, S and Pan, K and Pang, H and Parisi, A and Park, J and {Pe na Arellano}, F E and Pinto, I and Sago, N and Saito, S and Saito, Y and Sakai, K and Sakai, Y and Sakuno, Y and Sato, S and Sato, T and Sawada, T and Sekiguchi, T and Sekiguchi, Y and Shao, L and Shibagaki, S and Shimizu, R and Shimoda, T and Shimode, K and Shinkai, H and Shishido, T and Shoda, A and Somiya, K and Son, E J and Sotani, H and Sugimoto, R and Suresh, J and Suzuki, T and Suzuki, T and Tagoshi, H and Takahashi, H and Takahashi, R and Takamori, A and Takano, S and Takeda, H and Takeda, M and Tanaka, H and Tanaka, K and Tanaka, K and Tanaka, T and Tanaka, T and Tanioka, S and Tapia San Martin, E N and Telada, S and Tomaru, T and Tomigami, Y and Tomura, T and Travasso, F and Trozzo, L and Tsang, T and Tsao, J -S and Tsubono, K and Tsuchida, S and Tsuna, D and Tsutsui, T and Tsuzuki, T and Tuyenbayev, D and Uchikata, N and Uchiyama, T and Ueda, A and Uehara, T and Ueno, K and Ueshima, G and Uraguchi, F and Ushiba, T and {van Putten}, M H P M and Vocca, H and Wang, J and Washimi, T and Wu, C and Wu, H and Wu, S and Xu, W -R and Yamada, T and Yamamoto, K and Yamamoto, K and Yamamoto, T and Yamashita, K and Yamazaki, R and Yang, Y and Yokogawa, K and Yokoyama, J and Yokozawa, T and Yoshioka, T and Yuzurihara, H and Zeidler, S and Zhan, M and Zhang, H and Zhao, Y and Zhu, Z -H},
  year = 2021,
  month = may,
  journal = {Progress of Theoretical and Experimental Physics},
  volume = {2021},
  number = {5},
  eprint = {https://academic.oup.com/ptep/article-pdf/2021/5/05A103/37953064/ptaa120.pdf},
  pages = {05A103},
  issn = {2050-3911},
  doi = {10.1093/ptep/ptaa120}
}

@article{LIGO-detector2015,
   title={Advanced LIGO},
   volume={32},
   ISSN={1361-6382},
   url={http://dx.doi.org/10.1088/0264-9381/32/7/074001},
   DOI={10.1088/0264-9381/32/7/074001},
   number={7},
   journal={Classical and Quantum Gravity},
   publisher={IOP Publishing},
   author={Aasi, J and Abbott, B P and Abbott, R and Abbott, T and Abernathy, M R and Ackley, K and Adams, C and Adams, T and Addesso, P and Adhikari, R X and Adya, V and Affeldt, C and Aggarwal, N and Aguiar, O D and Ain, A and Ajith, P and Alemic, A and Allen, B and Amariutei, D and Anderson, S B and Anderson, W G and Arai, K and Araya, M C and Arceneaux, C and Areeda, J S and Ashton, G and Ast, S and Aston, S M and Aufmuth, P and Aulbert, C and Aylott, B E and Babak, S and Baker, P T and Ballmer, S W and Barayoga, J C and Barbet, M and Barclay, S and Barish, B C and Barker, D and Barr, B and Barsotti, L and Bartlett, J and Barton, M A and Bartos, I and Bassiri, R and Batch, J C and Baune, C and Behnke, B and Bell, A S and Bell, C and Benacquista, M and Bergman, J and Bergmann, G and Berry, C P L and Betzwieser, J and Bhagwat, S and Bhandare, R and Bilenko, I A and Billingsley, G and Birch, J and Biscans, S and Biwer, C and Blackburn, J K and Blackburn, L and Blair, C D and Blair, D and Bock, O and Bodiya, T P and Bojtos, P and Bond, C and Bork, R and Born, M and Bose, Sukanta and Brady, P R and Braginsky, V B and Brau, J E and Bridges, D O and Brinkmann, M and Brooks, A F and Brown, D A and Brown, D D and Brown, N M and Buchman, S and Buikema, A and Buonanno, A and Cadonati, L and Calderón Bustillo, J and Camp, J B and Cannon, K C and Cao, J and Capano, C D and Caride, S and Caudill, S and Cavaglià, M and Cepeda, C and Chakraborty, R and Chalermsongsak, T and Chamberlin, S J and Chao, S and Charlton, P and Chen, Y and Cho, H S and Cho, M and Chow, J H and Christensen, N and Chu, Q and Chung, S and Ciani, G and Clara, F and Clark, J A and Collette, C and Cominsky, L and Constancio, M and Cook, D and Corbitt, T R and Cornish, N and Corsi, A and Costa, C A and Coughlin, M W and Countryman, S and Couvares, P and Coward, D M and Cowart, M J and Coyne, D C and Coyne, R and Craig, K and Creighton, J D E and Creighton, T D and Cripe, J and Crowder, S G and Cumming, A and Cunningham, L and Cutler, C and Dahl, K and Dal Canton, T and Damjanic, M and Danilishin, S L and Danzmann, K and Dartez, L and Dave, I and Daveloza, H and Davies, G S and Daw, E J and DeBra, D and Del Pozzo, W and Denker, T and Dent, T and Dergachev, V and DeRosa, R T and DeSalvo, R and Dhurandhar, S and D´ıaz, M and Di Palma, I and Dojcinoski, G and Dominguez, E and Donovan, F and Dooley, K L and Doravari, S and Douglas, R and Downes, T P and Driggers, J C and Du, Z and Dwyer, S and Eberle, T and Edo, T and Edwards, M and Edwards, M and Effler, A and Eggenstein, H.-B and Ehrens, P and Eichholz, J and Eikenberry, S S and Essick, R and Etzel, T and Evans, M and Evans, T and Factourovich, M and Fairhurst, S and Fan, X and Fang, Q and Farr, B and Farr, W M and Favata, M and Fays, M and Fehrmann, H and Fejer, M M and Feldbaum, D and Ferreira, E C and Fisher, R P and Frei, Z and Freise, A and Frey, R and Fricke, T T and Fritschel, P and Frolov, V V and Fuentes-Tapia, S and Fulda, P and Fyffe, M and Gair, J R and Gaonkar, S and Gehrels, N and Gergely´, L Á and Giaime, J A and Giardina, K D and Gleason, J and Goetz, E and Goetz, R and Gondan, L and González, G and Gordon, N and Gorodetsky, M L and Gossan, S and Goßler, S and Gräf, C and Graff, P B and Grant, A and Gras, S and Gray, C and Greenhalgh, R J S and Gretarsson, A M and Grote, H and Grunewald, S and Guido, C J and Guo, X and Gushwa, K and Gustafson, E K and Gustafson, R and Hacker, J and Hall, E D and Hammond, G and Hanke, M and Hanks, J and Hanna, C and Hannam, M D and Hanson, J and Hardwick, T and Harry, G M and Harry, I W and Hart, M and Hartman, M T and Haster, C-J and Haughian, K and Hee, S and Heintze, M and Heinzel, G and Hendry, M and Heng, I S and Heptonstall, A W and Heurs, M and Hewitson, M and Hild, S and Hoak, D and Hodge, K A and Hollitt, S E and Holt, K and Hopkins, P and Hosken, D J and Hough, J and Houston, E and Howell, E J and Hu, Y M and Huerta, E and Hughey, B and Husa, S and Huttner, S H and Huynh, M and Huynh-Dinh, T and Idrisy, A and Indik, N and Ingram, D R and Inta, R and Islas, G and Isler, J C and Isogai, T and Iyer, B R and Izumi, K and Jacobson, M and Jang, H and Jawahar, S and Ji, Y and Jiménez-Forteza, F and Johnson, W W and Jones, D I and Jones, R and Ju, L and Haris, K and Kalogera, V and Kandhasamy, S and Kang, G and Kanner, J B and Katsavounidis, E and Katzman, W and Kaufer, H and Kaufer, S and Kaur, T and Kawabe, K and Kawazoe, F and Keiser, G M and Keitel, D and Kelley, D B and Kells, W and Keppel, D G and Key, J S and Khalaidovski, A and Khalili, F Y and Khazanov, E A and Kim, C and Kim, K and Kim, N G and Kim, N and Kim, Y.-M and King, E J and King, P J and Kinzel, D L and Kissel, J S and Klimenko, S and Kline, J and Koehlenbeck, S and Kokeyama, K and Kondrashov, V and Korobko, M and Korth, W Z and Kozak, D B and Kringel, V and Krishnan, B and Krueger, C and Kuehn, G and Kumar, A and Kumar, P and Kuo, L and Landry, M and Lantz, B and Larson, S and Lasky, P D and Lazzarini, A and Lazzaro, C and Le, J and Leaci, P and Leavey, S and Lebigot, E O and Lee, C H and Lee, H K and Lee, H M and Leong, J R and Levin, Y and Levine, B and Lewis, J and Li, T G F and Libbrecht, K and Libson, A and Lin, A C and Littenberg, T B and Lockerbie, N A and Lockett, V and Logue, J and Lombardi, A L and Lormand, M and Lough, J and Lubinski, M J and Lück, H and Lundgren, A P and Lynch, R and Ma, Y and Macarthur, J and MacDonald, T and Machenschalk, B and MacInnis, M and Macleod, D M and Magaña-Sandoval, F and Magee, R and Mageswaran, M and Maglione, C and Mailand, K and Mandel, I and Mandic, V and Mangano, V and Mansell, G L and Márka, S and Márka, Z and Markosyan, A and Maros, E and Martin, I W and Martin, R M and Martynov, D and Marx, J N and Mason, K and Massinger, T J and Matichard, F and Matone, L and Mavalvala, N and Mazumder, N and Mazzolo, G and McCarthy, R and McClelland, D E and McCormick, S and McGuire, S C and McIntyre, G and McIver, J and McLin, K and McWilliams, S and Meadors, G D and Meinders, M and Melatos, A and Mendell, G and Mercer, R A and Meshkov, S and Messenger, C and Meyers, P M and Miao, H and Middleton, H and Mikhailov, E E and Miller, A and Miller, J and Millhouse, M and Ming, J and Mirshekari, S and Mishra, C and Mitra, S and Mitrofanov, V P and Mitselmakher, G and Mittleman, R and Moe, B and Mohanty, S D and Mohapatra, S R P and Moore, B and Moraru, D and Moreno, G and Morriss, S R and Mossavi, K and Mow-Lowry, C M and Mueller, C L and Mueller, G and Mukherjee, S and Mullavey, A and Munch, J and Murphy, D and Murray, P G and Mytidis, A and Nash, T and Nayak, R K and Necula, V and Nedkova, K and Newton, G and Nguyen, T and Nielsen, A B and Nissanke, S and Nitz, A H and Nolting, D and Normandin, M E N and Nuttall, L K and Ochsner, E and O’Dell, J and Oelker, E and Ogin, G H and Oh, J J and Oh, S H and Ohme, F and Oppermann, P and Oram, R and O’Reilly, B and Ortega, W and O’Shaughnessy, R and Osthelder, C and Ott, C D and Ottaway, D J and Ottens, R S and Overmier, H and Owen, B J and Padilla, C and Pai, A and Pai, S and Palashov, O and Pal-Singh, A and Pan, H and Pankow, C and Pannarale, F and Pant, B C and Papa, M A and Paris, H and Patrick, Z and Pedraza, M and Pekowsky, L and Pele, A and Penn, S and Perreca, A and Phelps, M and Pierro, V and Pinto, I M and Pitkin, M and Poeld, J and Post, A and Poteomkin, A and Powell, J and Prasad, J and Predoi, V and Premachandra, S and Prestegard, T and Price, L R and Principe, M and Privitera, S and Prix, R and Prokhorov, L and Puncken, O and Pürrer, M and Qin, J and Quetschke, V and Quintero, E and Quiroga, G and Quitzow-James, R and Raab, F J and Rabeling, D S and Radkins, H and Raffai, P and Raja, S and Rajalakshmi, G and Rakhmanov, M and Ramirez, K and Raymond, V and Reed, C M and Reid, S and Reitze, D H and Reula, O and Riles, K and Robertson, N A and Robie, R and Rollins, J G and Roma, V and Romano, J D and Romanov, G and Romie, J H and Rowan, S and Rüdiger, A and Ryan, K and Sachdev, S and Sadecki, T and Sadeghian, L and Saleem, M and Salemi, F and Sammut, L and Sandberg, V and Sanders, J R and Sannibale, V and Santiago-Prieto, I and Sathyaprakash, B S and Saulson, P R and Savage, R and Sawadsky, A and Scheuer, J and Schilling, R and Schmidt, P and Schnabel, R and Schofield, R M S and Schreiber, E and Schuette, D and Schutz, B F and Scott, J and Scott, S M and Sellers, D and Sengupta, A S and Sergeev, A and Serna, G and Sevigny, A and Shaddock, D A and Shahriar, M S and Shaltev, M and Shao, Z and Shapiro, B and Shawhan, P and Shoemaker, D H and Sidery, T L and Siemens, X and Sigg, D and Silva, A D and Simakov, D and Singer, A and Singer, L and Singh, R and Sintes, A M and Slagmolen, B J J and Smith, J R and Smith, M R and Smith, R J E and Smith-Lefebvre, N D and Son, E J and Sorazu, B and Souradeep, T and Staley, A and Stebbins, J and Steinke, M and Steinlechner, J and Steinlechner, S and Steinmeyer, D and Stephens, B C and Steplewski, S and Stevenson, S and Stone, R and Strain, K A and Strigin, S and Sturani, R and Stuver, A L and Summerscales, T Z and Sutton, P J and Szczepanczyk, M and Szeifert, G and Talukder, D and Tanner, D B and Tápai, M and Tarabrin, S P and Taracchini, A and Taylor, R and Tellez, G and Theeg, T and Thirugnanasambandam, M P and Thomas, M and Thomas, P and Thorne, K A and Thorne, K S and Thrane, E and Tiwari, V and Tomlinson, C and Torres, C V and Torrie, C I and Traylor, G and Tse, M and Tshilumba, D and Ugolini, D and Unnikrishnan, C S and Urban, A L and Usman, S A and Vahlbruch, H and Vajente, G and Valdes, G and Vallisneri, M and van Veggel, A A and Vass, S and Vaulin, R and Vecchio, A and Veitch, J and Veitch, P J and Venkateswara, K and Vincent-Finley, R and Vitale, S and Vo, T and Vorvick, C and Vousden, W D and Vyatchanin, S P and Wade, A R and Wade, L and Wade, M and Walker, M and Wallace, L and Walsh, S and Wang, H and Wang, M and Wang, X and Ward, R L and Warner, J and Was, M and Weaver, B and Weinert, M and Weinstein, A J and Weiss, R and Welborn, T and Wen, L and Wessels, P and Westphal, T and Wette, K and Whelan, J T and Whitcomb, S E and White, D J and Whiting, B F and Wilkinson, C and Williams, L and Williams, R and Williamson, A R and Willis, J L and Willke, B and Wimmer, M and Winkler, W and Wipf, C C and Wittel, H and Woan, G and Worden, J and Xie, S and Yablon, J and Yakushin, I and Yam, W and Yamamoto, H and Yancey, C C and Yang, Q and Zanolin, M and Zhang, Fan and Zhang, L and Zhang, M and Zhang, Y and Zhao, C and Zhou, M and Zhu, X J and Zucker, M E and Zuraw, S and Zweizig, J},
   year={2015},
   month=Mar, pages={074001} }

@article{Acernese_2014,
   title={Advanced Virgo: a second-generation interferometric gravitational wave detector},
   volume={32},
   ISSN={1361-6382},
   url={http://dx.doi.org/10.1088/0264-9381/32/2/024001},
   DOI={10.1088/0264-9381/32/2/024001},
   number={2},
   journal={Classical and Quantum Gravity},
   publisher={IOP Publishing},
   author={Acernese, F and Agathos, M and Agatsuma, K and Aisa, D and Allemandou, N and Allocca, A and Amarni, J and Astone, P and Balestri, G and Ballardin, G and Barone, F and Baronick, J-P and Barsuglia, M and Basti, A and Basti, F and Bauer, Th S and Bavigadda, V and Bejger, M and Beker, M G and Belczynski, C and Bersanetti, D and Bertolini, A and Bitossi, M and Bizouard, M A and Bloemen, S and Blom, M and Boer, M and Bogaert, G and Bondi, D and Bondu, F and Bonelli, L and Bonnand, R and Boschi, V and Bosi, L and Bouedo, T and Bradaschia, C and Branchesi, M and Briant, T and Brillet, A and Brisson, V and Bulik, T and Bulten, H J and Buskulic, D and Buy, C and Cagnoli, G and Calloni, E and Campeggi, C and Canuel, B and Carbognani, F and Cavalier, F and Cavalieri, R and Cella, G and Cesarini, E and Mottin, E Chassande- and Chincarini, A and Chiummo, A and Chua, S and Cleva, F and Coccia, E and Cohadon, P-F and Colla, A and Colombini, M and Conte, A and Coulon, J-P and Cuoco, E and Dalmaz, A and D’Antonio, S and Dattilo, V and Davier, M and Day, R and Debreczeni, G and Degallaix, J and Deléglise, S and Pozzo, W Del and Dereli, H and Rosa, R De and Fiore, L Di and Lieto, A Di and Virgilio, A Di and Doets, M and Dolique, V and Drago, M and Ducrot, M and Endrőczi, G and Fafone, V and Farinon, S and Ferrante, I and Ferrini, F and Fidecaro, F and Fiori, I and Flaminio, R and Fournier, J-D and Franco, S and Frasca, S and Frasconi, F and Gammaitoni, L and Garufi, F and Gaspard, M and Gatto, A and Gemme, G and Gendre, B and Genin, E and Gennai, A and Ghosh, S and Giacobone, L and Giazotto, A and Gouaty, R and Granata, M and Greco, G and Groot, P and Guidi, G M and Harms, J and Heidmann, A and Heitmann, H and Hello, P and Hemming, G and Hennes, E and Hofman, D and Jaranowski, P and Jonker, R J G and Kasprzack, M and Kéfélian, F and Kowalska, I and Kraan, M and Królak, A and Kutynia, A and Lazzaro, C and Leonardi, M and Leroy, N and Letendre, N and Li, T G F and Lieunard, B and Lorenzini, M and Loriette, V and Losurdo, G and Magazzù, C and Majorana, E and Maksimovic, I and Malvezzi, V and Man, N and Mangano, V and Mantovani, M and Marchesoni, F and Marion, F and Marque, J and Martelli, F and Martellini, L and Masserot, A and Meacher, D and Meidam, J and Mezzani, F and Michel, C and Milano, L and Minenkov, Y and Moggi, A and Mohan, M and Montani, M and Morgado, N and Mours, B and Mul, F and Nagy, M F and Nardecchia, I and Naticchioni, L and Nelemans, G and Neri, I and Neri, M and Nocera, F and Pacaud, E and Palomba, C and Paoletti, F and Paoli, A and Pasqualetti, A and Passaquieti, R and Passuello, D and Perciballi, M and Petit, S and Pichot, M and Piergiovanni, F and Pillant, G and Piluso, A and Pinard, L and Poggiani, R and Prijatelj, M and Prodi, G A and Punturo, M and Puppo, P and Rabeling, D S and Rácz, I and Rapagnani, P and Razzano, M and Re, V and Regimbau, T and Ricci, F and Robinet, F and Rocchi, A and Rolland, L and Romano, R and Rosińska, D and Ruggi, P and Saracco, E and Sassolas, B and Schimmel, F and Sentenac, D and Sequino, V and Shah, S and Siellez, K and Straniero, N and Swinkels, B and Tacca, M and Tonelli, M and Travasso, F and Turconi, M and Vajente, G and van Bakel, N and van Beuzekom, M and van den Brand, J F J and Van Den Broeck, C and van der Sluys, M V and van Heijningen, J and Vasúth, M and Vedovato, G and Veitch, J and Verkindt, D and Vetrano, F and Viceré, A and Vinet, J-Y and Visser, G and Vocca, H and Ward, R and Was, M and Wei, L-W and Yvert, M and żny, A Zadro and Zendri, J-P},
   year={2014},
   month=Dec, pages={024001} }

@article{Fishbach_2026,
   title={Where are Gaia’s small black holes?},
   volume={371},
   ISSN={1572-946X},
   url={http://dx.doi.org/10.1007/s10509-026-04554-8},
   DOI={10.1007/s10509-026-04554-8},
   number={4},
   journal={Astrophysics and Space Science},
   publisher={Springer Science and Business Media LLC},
   author={Fishbach, Maya and Breivik, Katelyn and Willcox, Reinhold and van Son, L. A. C.},
   year={2026},
   month=Apr }
\bibliographystyle{aasjournalv7}



\end{document}